\pdfoutput=1
\PassOptionsToPackage{table}{xcolor}
\documentclass{article}
\let\savedaddcontentsline\addcontentsline
\usepackage{iclr2027_conference,times}
\let\addcontentsline\savedaddcontentsline

\usepackage{amsmath,amsfonts,bm}

\def\eqref#1{equation~\ref{#1}}

\def\1{\bm{1}}

\DeclareMathAlphabet{\mathsfit}{\encodingdefault}{\sfdefault}{m}{sl}
\SetMathAlphabet{\mathsfit}{bold}{\encodingdefault}{\sfdefault}{bx}{n}

\newcommand{\papertitle}{DiffOps: Efficiently Solving Diffusion Inverse Problems with Operator-Aware Optimization}
\newcommand{\papertitleformatted}{DiffOps: Efficiently Solving Diffusion Inverse\\Problems with Operator-Aware Optimization}

\usepackage{url}
\usepackage{amsmath,amssymb,amsthm}
\usepackage{booktabs}
\usepackage{array}
\usepackage{graphicx}
\usepackage[table]{xcolor}
\usepackage{multirow}
\usepackage{algorithm}
\usepackage{algorithmic}
\usepackage{microtype}
\usepackage{capt-of}
\usepackage{placeins}
\usepackage{etoolbox}
\usepackage{hyperref}

\definecolor{rowtint}{gray}{0.93}
\definecolor{linkblue}{RGB}{26,67,116}
\newcommand{\B}[1]{\textbf{#1}}
\newcommand{\U}[1]{\underline{#1}}
\newtheorem{proposition}{Proposition}
\setcitestyle{citesep={,},yysep={,}}

\title{\papertitleformatted}
\author{Hao Chen \& Scott S. Howard\thanks{Correspondence: \href{mailto:showard@nd.edu}{\texttt{showard@nd.edu}}.} \\
Department of Electrical Engineering, University of Notre Dame \\
Notre Dame, IN 46556, USA}

\hypersetup{
  pdftitle={\papertitle},
  pdfauthor={Hao Chen and Scott S. Howard},
  hypertexnames=false,
  colorlinks=true,
  linkcolor=linkblue,
  citecolor=linkblue,
  urlcolor=linkblue
}

\renewcommand{\topfraction}{0.75}
\renewcommand{\bottomfraction}{0.45}
\renewcommand{\textfraction}{0.15}
\renewcommand{\floatpagefraction}{0.9}

\iclrfinalcopy

\begin{document}
\maketitle
\lhead{Preprint.}

\begin{abstract}
Diffusion models provide expressive priors that can improve reconstruction from incomplete or noisy measurements for ill-posed inverse problems. However, existing methods often apply a uniform measurement-correction procedure across diverse inverse problems, despite substantial differences in measurement models and numerical requirements. To address this limitation, we introduce DiffOps, a flexible framework that integrates operator-aware optimization into diffusion-based reconstruction. In this framework, diffusion first provides learned prior information to guide reconstruction where measurements alone cannot fully determine the signal, after which numerical corrections exploit the available operator structure to enforce measurement consistency. As a result, classical operator-selection principles can be integrated directly within diffusion iterations according to the numerical demands of each specific problem. Through experiments on both image restoration and scientific imaging tasks, we demonstrate that DiffOps achieves competitive or superior reconstruction quality and robustness while requiring fewer diffusion-network evaluations.
\end{abstract}

\section{Introduction}

Diffusion models provide implicit learned priors for signal reconstruction in ill-posed inverse problems across diverse acquisition modalities. A pretrained diffusion prior can be reused across different measurement operators without task-specific retraining~\citep{song2021sde,wu2024pnpdm}. Existing approaches have combined diffusion with different correction strategies, including spectral updates, nullspace projections, and approximate likelihood guidance. These methods have demonstrated their effectiveness in image restoration by combining learned priors with a specified measurement operator and observation model~\citep{kawar2022ddrm,wang2023ddnm,chung2023dps}. However, measurement operators often have distinct physical and numerical properties across applications, whereas many existing methods rely on a common correction procedure across different inverse problems.

As diffusion-based solvers are applied to an increasingly broad range of scientific inverse problems, they encounter forward models with distinct structures and numerical challenges~\citep{zheng2025inversebench,chung2023diffusionmbir,feng2023scorepriors,zheng2025enkg}. A single diffusion-based correction strategy is therefore unlikely to suit all classes of problems. Classical optimization addresses this issue by choosing algorithms according to the physical and numerical properties of each problem~\citep{rice1976algorithmselection,nocedal2006numerical}. This motivates bringing the same operator-aware principle into diffusion-based reconstruction.

Recent decoupled approaches offer an alternative framework for diffusion-based reconstruction by separating the denoising step from measurement correction, without requiring the diffusion step to follow the time-noise trajectory~\citep{zhang2024daps,zhu2023diffpir,chen2025dapspp,wu2024pnpdm}, which makes operator-aware correction practical. Specifically, this separation allows each correction step to be tailored to the measurement operator and the noise model. Building on this observation, we introduce DiffOps, an operator-aware framework for diffusion inverse problems. At each noise level, the diffusion model provides a reference estimate that initializes and anchors the numerical correction, while the measurement model and available operator information determine the appropriate update. Spectral structure, derivative availability, and nonlinearity guide the solver selection, while the noise model determines the data-fidelity term~\citep{nocedal2006numerical}. After sampling, the pretrained diffusion prior provides the regularization for this local problem while the outer denoising process remains decoupled from the local optimization for flexible jumps across diffusion timesteps. The regularization weight controls adherence to the diffusion estimate, and the solver budget controls the numerical effort devoted to measurement correction.

We evaluate DiffOps on synthetic operators with FFHQ benchmarks and scientific imaging problems spanning linear and nonlinear operators under realistic measurement noise. DiffOps achieves competitive or improved reconstruction quality and robustness while requiring fewer diffusion-network evaluations. More broadly, our results show that diffusion-based inverse problem reconstruction does not need to rely on a single numerical procedure across all inverse problems. A learned diffusion prior can instead serve purely as the prior, with corrections adapted to each measurement operator. This aligns modern diffusion-based reconstruction with classical algorithm-selection principles.

Our contributions are summarized as follows:
\begin{enumerate}
\item \textbf{Operator-aware formulation.} We extend the decoupled reconstruction perspective by using problem-dependent numerical solver selection, grounded in the measurement model and operator structure, within a shared iteration pipeline.
\item \textbf{Flexible numerical correction.} Based on analytical analysis and numerical experiments, we accommodate different solvers according to the local requirements and illustrate where diffusion helps in these iterative updates.
\item \textbf{Evaluation across operator classes.} We demonstrate competitive or improved reconstruction quality and robustness with fewer diffusion-network function evaluations (NFE), on synthetic benchmarks and scientific imaging problems spanning different types of operators.
\end{enumerate}

\section{Preliminaries and Related Work}
\label{sec-related}

\paragraph{Solving inverse problems with diffusion inference.} For the inverse problem of recovering a clean signal $x$ from measurements $y\sim p(y\mid x)$ via inference under the posterior $p(x\mid y)$, Bayes' rule gives $p(x\mid y)=p(y\mid x)p(x)/p(y)$. The acquisition model specifies the likelihood for a candidate $x$ and defines the data-fidelity term
\begin{equation}
\mathcal L(x)=-\log p(y\mid x).
\end{equation}
With a pretrained diffusion prior, posterior sampling requires the score of the noise-level posterior $p_t(x_t\mid y)$. Here, $x_t=x+\sigma_t\varepsilon$, with $\varepsilon\sim\mathcal N(0,I)$, is the Gaussian-corrupted signal, and $p_t$ denotes its prior marginal density. Under this diffusion process, Bayes' rule can be reformulated at the score level as
\begin{equation}
\begin{aligned}
\nabla_{x_t}\log p_t(x_t\mid y)
&=\nabla_{x_t}\log p_t(x_t)
+\nabla_{x_t}\log p_t(y\mid x_t).
\end{aligned}
\label{eq-posterior}
\end{equation}

The pretrained diffusion model provides an estimate of the prior score function~\citep{song2019score,ho2020ddpm,song2021sde,karras2022edm}. However, the noise-level likelihood $p_t(y\mid x_t)$ should, in theory, be calculated by averaging the measurement likelihood over the conditional distribution $p(x_0\mid x_t)$~\citep{chung2023dps}. Evaluating this average and its logarithmic gradient with respect to $x_t$ is generally intractable~\citep{daras2024survey}.

A practical approximation replaces this conditional average with the measurement likelihood evaluated at a single clean-signal estimate. Under Gaussian corruption, one choice is a learned denoiser that approximates the conditional mean given by the Tweedie identity~\citep{chung2023dps}:
\begin{equation}
\hat x_0(x_t)=D_\theta(x_t,\sigma_t)\approx\mathbb E[x_0\mid x_t].
\label{eq-denoiser}
\end{equation}
The estimate $\hat x_0(x_t)$ can also be obtained by numerically integrating the probability-flow ODE from $x_t$~\citep{zhang2024daps,lu2025dpm}. DiffOps switches to this ODE estimate below a noise level $\bar\sigma$ (Appendix~\ref{sup:algo-loop}). 

Thus, we approximate the noisy likelihood $p_t(y\mid x_t)$ by $p(y\mid\mathcal A(\hat x_0(x_t)))$ for a given forward operator $\mathcal A$ and reformulate the data-fidelity term as $\mathcal L(x)=-\log p(y\mid\mathcal A(x))$. This gives the approximate conditional score:
\begin{equation}
\nabla_{x_t}\log p_t(x_t\mid y)\approx\nabla_{x_t}\log p_t(x_t)
-\nabla_{x_t}\mathcal L\big(\hat x_0(x_t)\big).
\label{eq-conditional-score}
\end{equation}
This means that the measurement gradient is propagated through the estimate $\hat x_0(x_t)$ after denoising.

\paragraph{Separating the prior update from the measurement correction.} Variable-splitting and decoupled annealing methods directly incorporate the measurement-consistency term into clean-signal space during each correction step, together with the prior term~\citep{zhu2023diffpir,wu2024pnpdm,zhang2024daps}. Given the denoised estimate $\hat x_0(x_t)$ at a fixed noise level, a generic correction step combines the measurement gradient with the conditional prior score:
\begin{equation}
x^{(j+1)}=x^{(j)}
+\eta_t\left[
\nabla_x\log p\bigl(x^{(j)}\mid x_t\bigr)
-\nabla_x\mathcal L\bigl(x^{(j)}\bigr)
\right]
+\xi^{(j)}.
\label{eq-inner}
\end{equation}
Here, $\eta_t$ is the step size, and $\xi^{(j)}$ is an optional stochastic noise term. The basic premise of these decoupled structures is to retain the time-marginal distribution $p_t(x_t\mid y)$ of the diffusion at each level $t$. Under an isotropic Gaussian approximation centered at $\hat x_0(x_t)$, the prior score becomes proportional to $-\bigl(x^{(j)}-\hat x_0(x_t)\bigr)$. 
Sampling-based methods~\citep{wu2024pnpdm,zhang2024daps} can potentially recover variability by applying an MCMC step, thereby exploring the local posterior. In contrast, optimization-based methods~\citep{xu2025rethinking,zhu2023diffpir} seek the minimizer of the objective function:
\begin{equation}
x_0\approx\arg\min_x\left\{
\mathcal L(x)+\frac{\lambda_t}{2}\|x-\hat x_0(x_t)\|^2\right\},
\label{eq-inner_objective}
\end{equation}
in which $\lambda_t>0$ controls adherence to the initial estimate from prior information relative to the measurement loss. Fully decoupled formulations go further by relaxing the time-marginal consistency imposed by the annealed flow~\citep{chen2025dapspp} and treating measurement correction as a standalone numerical problem.

The same separation of the prior and data terms has been applied across a range of reconstruction problems~\citep{venkatakrishnan2013pnp}, with the numerical form of the correction varying across them. Within diffusion solvers, DDS~\citep{chung2024dds} and DDfire~\citep{bendel2025ddfire} solve the linear-Gaussian case of Eq.~\ref{eq-inner_objective} with conjugate gradients or an SVD inside few-step samplers, and ReSample~\citep{song2024resample} enforces hard data consistency in latent space; each fixes one correction mechanism. Denoiser-based splitting, from plug-and-play onward, uses FFT, conjugate-gradient, or proximal updates~\citep{zhang2021plugandplay,kamilov2023pnp}, and ensemble-based diffusion methods use forward evaluations to approximate black-box models~\citep{zheng2025enkg,wang2025sgekdp}. Benchmark comparisons across various scientific problems~\citep{zheng2025inversebench} reveal that a general diffusion inverse problem method effective on one class of forward models can lose accuracy on another.

\paragraph{Algorithm selection and numerical structure.} For a fixed prior estimate, the local update in Eq.~\ref{eq-inner_objective} has the classical form of Tikhonov regularization, pulling the solution toward the reference state $\hat{x}_{0}$~\citep{engl1996regularization,hansen1998rankdeficient}. Accordingly, solving this regularized inverse problem with a classical numerical algorithm relies on the structure of the forward model under the operator $\mathcal A$ and the likelihood update~\citep{rice1976algorithmselection,nocedal2006numerical}. As such, the local optimal solution for a linear Gaussian model with noise scale $\sigma_y$ satisfies
\begin{equation}
\big(\mathcal A^*\mathcal A+\lambda_t\sigma_y^2I\big)x_0^\ast
=\mathcal A^*y+\lambda_t\sigma_y^2\hat x_0,
\label{eq-normal}
\end{equation}
where $\mathcal A^*$ is the adjoint, and increasing $\lambda_t$ improves the conditioning while shifting the weight between the measurements and the reference estimate.

The structure of Eq.~\ref{eq-normal} provides general guidance for algorithm selection: when the normal operator has a tractable diagonalization, it can be solved spectrally using a Wiener filter~\citep{wiener1949,hansen1998rankdeficient}; conjugate gradients are useful when only matrix-free forward and adjoint products are available~\citep{shewchuk1994introduction}, making the method computationally practical for large linear systems~\citep{nocedal2006numerical}. For nonlinear operators, the local linearization varies with the current iterate, so the analysis depends on the local geometry. The Jacobian $J(x)=\partial\mathcal A(x)/\partial x$ describes the local sensitivity, while $J^{\mathsf T}J/\sigma_y^2$ provides an approximate Hessian~\citep{nocedal2006numerical}. When direct derivatives are unavailable, such as for a black-box forward model, derivative-free methods use forward evaluations to construct a tractable local approximation~\citep{iglesias2013eki,larson2019derivative}. 

As diffusion annealing changes the reference estimate and regularization weight, each noise level presents a distinct numerical problem. The solver therefore follows the forward operator and its numerical structure rather than a generic prescription. The numerical method and computational budget can then be chosen according to the operator and the requirements at that noise level.

\section{Method}
\label{sec-method}
\begin{figure}[!htbp]
\centering
\begin{minipage}[t]{0.48\textwidth}
\centering
\includegraphics[width=\linewidth]{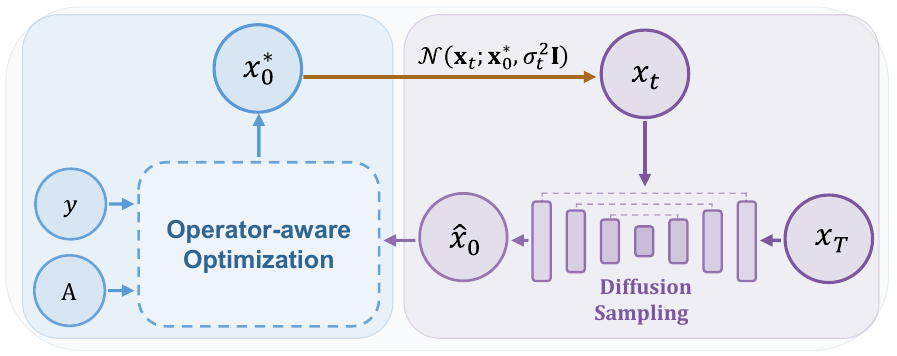}
\caption{Overview of DiffOps. Diffusion supplies the reference $\hat x_0$. It initializes and anchors the correction under measurements $y$ and operator $\mathcal A$. The reference and regularization weight stay fixed during the inner solve. }
\label{fig:pipeline}
\end{minipage}\hfill
\begin{minipage}[t]{0.5\textwidth}
\centering
\includegraphics[width=\linewidth]{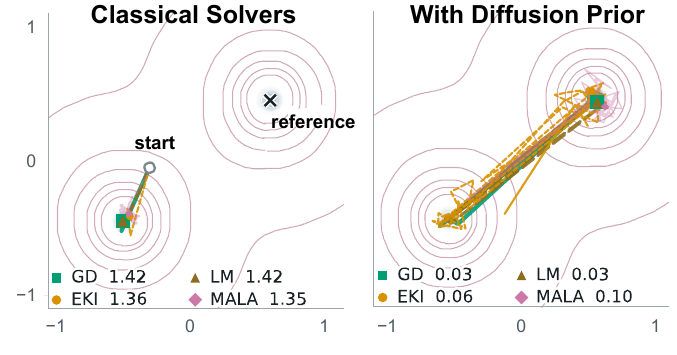}
\caption{Classical solvers (left) and the same solvers
with diffusion (right) on a two-dimensional nonconvex
problem. Contours show data misfit, the cross marks the truth, and legend values indicate endpoint errors.}
\label{fig:demo2d}
\end{minipage}
\end{figure}

Built on the decoupled formulation~\citep{zhang2024daps,chen2025dapspp}, we use Eq.~\ref{eq-inner_objective} as the core correction rule to define a standalone operator-aware optimization strategy as shown in the pipeline in Fig.~\ref{fig:pipeline}. The objective has the same form as in DAPS and DiffPIR~\citep{zhang2024daps,zhu2023diffpir}, but its anchor acts as a geometric local constraint around the denoiser output rather than as an approximation of the diffusion prior, so each noise level becomes a standalone classical problem.

At each diffusion level, the denoiser reference and regularization
weight are held fixed during the measurement-correction solve. The regularization scale depends on the diffusion prior and the current noise level, and on whether noise corrupts the range space of $\mathcal A$.
\subsection{The local data update given a diffusion prior}
\label{sec-interface}
\paragraph{Diffusion regularization.}
At diffusion level $t$, the local correction optimizes $x$ by taking the denoised estimate $\hat x_0(x_t)$ as the starting point after diffusion sampling from the noisy state $x_t$, followed by operator-aware optimization under measurement $y$ and operator $\mathcal A$, given by:
\begin{equation}
F_t(x)=\mathcal L(x)+\frac{\lambda_t}{2}
\|x-\hat x_0(x_t)\|^2.
\label{eq-interface}
\end{equation}
Diffusion therefore provides two forms of regularization. First, implicit regularization arises from the warm start at $\hat{x}_0(x_t)$, which supplies the components that the measurements cannot determine. Second, diffusion provides explicit regularization through a local constraint centered on $\hat{x}_0(x_t)$, which limits the measurement noise that the correction can inject. We view this term as a local constraint that keeps the corrected solution in the neighborhood of $\hat{x}_0(x_t)$, rather than merely as a heuristic approximation to the score of the diffusion prior. Accordingly, the coefficient $\lambda_t$ determines the relative contribution of this local regularization constraint with respect to the prescribed data-fidelity term. Given $\hat{x}_0(x_t)$, the corrected estimate $x_0^\ast$ is the output of the selected solver on this objective and need not be its exact minimizer, because intermediate outputs are re-noised before the next stage and exact minimization matters mainly at the final noise level (Appendix~\ref{sup:algo-loop}). We therefore use a small, fixed number of solver steps at every level, rather than solving each subproblem to convergence.

\paragraph{Uncertainty at each noise level.}
At fixed $x_t$, following the Gaussian approximations of $p(x_0\mid x_t)$ in prior work~\citep{song2023pigdm,zhang2024daps}, we characterize the sampling uncertainty as $\mathcal{N}\bigl(\hat x_0(x_t),\sigma_t^2 I/\beta\bigr)$, where $\beta$ is assumed constant across all noise levels $t$. Accordingly, the negative log-density, $\beta\|x-\hat x_0(x_t)\|^2/(2\sigma_t^2)$, induces the local explicit regularization, yielding
\begin{equation}
\lambda_t=\frac{\beta}{\sigma_t^2}.
\label{eq-lambda}
\end{equation}
Here, $\beta$ is set per noise model (Appendix~\ref{sup:settings}) and held fixed throughout the diffusion annealing process.

For a Gaussian inverse problem, the normalized data-fidelity term is given by $\mathcal{L}(x)=\|\mathcal{A}(x)-y\|^2/(2\sigma_y^2)$. Combining this with the regularization scale $\lambda_t$ yields the relative weighting $\beta\sigma_y^2/\sigma_t^2$. Consequently, a larger $\beta$ reflects lower uncertainty in the diffusion reference and more strongly constrains the iterate toward the denoiser estimate. In practice, $\beta$ depends on the diffusion prior and on whether noise corrupts the range space of $\mathcal A$: noiseless measurements permit $\beta=0$, whereas noisy ones need $\beta>0$ to avoid fitting the noise.

\subsection{Operator-aware optimization with diffusion iterations}
\label{sec-pipeline}

\paragraph{Local iteration update.} At each diffusion level, the warm-start estimate $\hat x_0(x_t)$ and the weight $\lambda_t$ jointly determine the measurement correction. According to Eq.~\ref{eq-lambda}, the explicit regularization weight varies with the diffusion noise level, thereby permitting larger measurement-driven corrections at noisier stages while more strongly anchoring the estimate to the diffusion reference at lower-noise stages. Moreover, even under the same diffusion-scheduler annealing step, the inner optimization at each $\sigma_t$ may employ different correction methods depending on the requirements of the specific inverse problem. Consequently, the measurement operator determines how Eq.~\ref{eq-interface} is solved locally.

The explicit regularization term therefore contributes $\lambda_t I$ to the local curvature. If $L_{\rm data}$ bounds the smoothness of the data-fidelity term, a conservative first-order update for the inner solver in Eq.~\ref{eq-inner} is given by
\begin{equation}
x^{(j+1)}
=
x^{(j)}
-\eta_t
\left[
\nabla\mathcal L(x^{(j)})
+
\lambda_t\bigl(x^{(j)}-\hat x_0(x_t)\bigr)
\right],
\qquad
\eta_t\leq\frac{1}{L_{\rm data}+\lambda_t}.
\label{eq-annealed-inner-step}
\end{equation}
Thus, the diffusion schedule governs not only the strength of the reference constraint but also the numerical scale of the correction step. As the noise level decreases and $\lambda_t$ increases, the correction becomes more strongly anchored to $\hat x_0(x_t)$, while the admissible first-order step size correspondingly decreases. For other solver families, the same $\lambda_t$ enters through shifted linear systems, proximal updates, or local curvature models.

\paragraph{Operator-aware solver selection.} Classical solvers can be selected according to the analytical and numerical structure of the forward operator. For diagonalizable linear operators, Wiener filtering provides a closed-form spectral solution. When explicit access to $\mathcal{A}$ and $\mathcal{A}^\ast$ is available, matrix-free conjugate gradient (CG) methods can be applied in a Krylov subspace. For more general operators, gradient descent (GD) provides general-purpose first-order updates combined with the diffusion prior, whereas available Jacobian or curvature information can be used by higher-order methods, including quasi-Newton (L-BFGS)~\citep{liu1989lbfgs} and Gauss--Newton (GN)/Levenberg--Marquardt (LM)~\citep{levenberg1944,marquardt1963} algorithms. When the forward model is treated as a black box, derivative-free or ensemble methods, such as ensemble Kalman inversion (EKI), can provide effective approximations based on empirical means and covariances. Moreover, operator-splitting frameworks such as the alternating direction method of multipliers (ADMM)~\citep{boyd2011admm} can separate the data-fidelity term from the regularizer through alternating proximal updates. Non-Gaussian observation models, such as Poisson noise, can keep their exact likelihood through the Poisson negative log-likelihood, with expectation-maximization (EM) iterations~\citep{richardson1972,shepp1982em} used for optimization rather than Gaussian approximations. These approaches are different numerical solutions of the same fixed-reference correction objective; explicit solver derivations are provided in Appendix~\ref{sup:algo-solvers}.

The diffusion reference supplies prior information when measurement fitting alone is insufficient. Figure~\ref{fig:demo2d} illustrates this in a two-dimensional nonconvex problem with symmetric measurement ambiguity: classical runs remain in the basin opposite the ground truth, whereas annealed runs converge near it. Appendix~\ref{sup:synthetic} examines additional initializations and seeds, distinguishing basin selection from regularization of noisy or weakly constrained estimates. For unconstrained linear Gaussian subproblems, unpreconditioned CG initialized at $\hat{x}_0(x_t)$ preserves the reference nullspace component at every well-defined iterate in exact arithmetic (Proposition~\ref{prop:sup-krylov}). This result holds even with finite inner iterations and $\lambda_t=0$, thereby making the role of initialization evident. Inner iterations refine the current subproblem, whereas diffusion evaluations update the reference.

\subsection{Nonlinear operators}
\label{sec-nonlinear}

For a nonlinear forward operator $\mathcal{A}$, the local measurement sensitivity varies with the current iterate. Under a Gaussian likelihood, first-order updates use $J(x)^{\mathsf{T}}(\mathcal{A}(x)-y)/\sigma_y^2$, whereas Gauss--Newton updates additionally incorporate the curvature model $J(x)^{\mathsf{T}}J(x)/\sigma_y^2+\lambda_t I$. This directional scaling can help resolve poorly conditioned local subproblems, though its effectiveness depends on the linearization accuracy and the solver budget. Appendix~\ref{sup:m6} provides a detailed analysis of this distinction.

Global ambiguity is common in phase retrieval problems, where improving a local fit does not guarantee converging to the desired solution basin. Consequently, evaluating the success rate of reaching the target basin relative to the reference is important. For this reason, our framework adopts a mixed-solver strategy that moves from global exploration at high noise levels to local refinement as the noise decreases; in practice, the switch is made at a fixed noise level. Pointwise clipping in high-dynamic-range (HDR) imaging presents a distinct challenge, as saturated coordinates yield zero local measurement gradients for nonlinear problems. When minimizing an uncoupled objective initialized at the reference point, both gradient and diagonal Gauss--Newton steps leave these saturated coordinates unchanged during the inner solve. Alternatively, ensemble methods can capture a measurement response via finite perturbations that cross the clipping threshold into the unsaturated regime.

Together, these cases show that the correction mechanism should reflect the operator's available information and constraints while preserving a unified reference-based interface. The solver choice resolves the local numerical subproblem, whereas the prior guides the reconstruction in directions where the measurements provide insufficient information.
\section{Experiments}
\label{sec-exp}

We evaluate DiffOps in two complementary settings. Image-restoration benchmarks test the operator-aware correction with the same FFHQ pretrained prior~\citep{karras2019stylegan}, and scientific imaging tasks test it under domain-specific acquisition physics and task-specific priors~\citep{zheng2025inversebench}.

\paragraph{Datasets and priors.} The image-restoration benchmark uses $100$ held-out FFHQ images at $256\times256$~\citep{karras2019stylegan}, and a single pretrained unconditional FFHQ diffusion model is used for all operators without task-specific retraining. The scientific benchmarks cover four tasks: $96$ fastMRI knee slices~\citep{zbontar2018fastmri}, $100$ synthetic black-hole images per observation-coverage level, $100$ fluorescence microscopy images per point-spread function (PSF) and photon level, and $100$ permittivity fields for inverse scattering. Each scientific task uses its own pretrained diffusion prior. Dataset preprocessing, forward-model configurations, and normalization are described in Appendices~\ref{sup:ffhq} and~\ref{sup:sci}.

\paragraph{Measurement generation.} The FFHQ operators are box inpainting, $4\times$ bicubic downsampling, Gaussian and motion blur, pointwise saturation, network-based nonlinear blur~\citep{tran2021blur}, and Fourier phase retrieval, following established protocols in a single run~\citep{chung2023dps,zhang2024daps}. Gaussian measurement noise has $\sigma_y=0.05$ on $[-1,1]$, and phase-retrieval noise is specified on Fourier magnitudes in $[0,1]$. MRI uses a multi-coil model with fourfold acceleration ($R=4$) on both simulated $k$-space and raw scanner data. Black-hole imaging~\citep{chael2018ehtim,eht2019imaging} uses gain-invariant closure phases and log closure amplitudes at $3\%$, $10\%$, and $100\%$ observation coverage. Poisson deconvolution uses about $10$ and $100$ expected photons at full intensity on FFHQ and microscopy images. Inverse scattering uses a dense Green's-function operator with additive complex Gaussian noise~\citep{zheng2025inversebench}.

\paragraph{Baselines and configurations.} On FFHQ, we compare DiffOps with DPS, DAPS, and DAPS++~\citep{chung2023dps,zhang2024daps,chen2025dapspp}, and with DDRM, DDNM, DiffPIR, and DCDP~\citep{kawar2022ddrm,wang2023ddnm,zhu2023diffpir,li2024dcdp}. On the scientific tasks, we compare with DPS, DAPS, PnP-DM, and RED-diff~\citep{wu2024pnpdm,mardani2024reddiff}. All baselines use their official implementations and recommended task-specific hyperparameters, and controlled experiments share the same measurement noise realizations. The selected solvers, regularization weights, inner iteration budgets, and annealing schedules are listed in Appendix~\ref{sup:settings}. All DiffOps experiments run on an NVIDIA A10 GPU.
\begin{figure}[!htbp]
\centering
\includegraphics[width=1\textwidth]{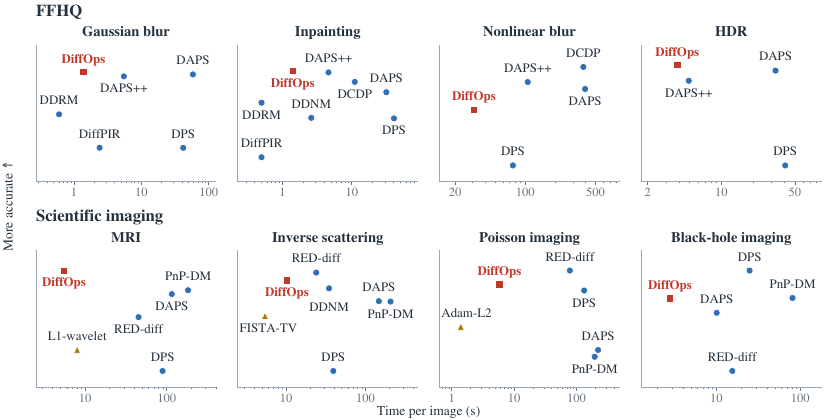}
\caption{Reconstruction quality and runtime across eight inverse problems. Each score averages the task's quality metrics after orienting each metric so that higher is better and min--max normalizing it across the methods in the panel. Runtime is measured as the total wall-clock time, including all inner solves for a single run. Higher scores and shorter runtimes are preferred.}
\label{fig:overview}
\end{figure}
\paragraph{Evaluation.} We evaluate FFHQ restorations using PSNR, SSIM, LPIPS, and FID. We measure phase-retrieval success as the fraction of images with PSNR exceeding \(20\) dB after resolving the \(180^\circ\) ambiguity, from one run per image. Scientific benchmarks combine standard image-quality metrics with domain-specific measurement fidelity, and complete metric specifications are provided in Appendices~\ref{sup:ffhq} and~\ref{sup:sci}. Task-specific measures address acquisition ambiguities and resolution, separating image resemblance from agreement with measurements. NFE counts diffusion-network evaluations and excludes inner operator evaluations. Reported runtimes reflect each method's native configuration, measured on a single NVIDIA A10 GPU and inclusive of all inner solves. The vertical axis in each panel of Fig.~\ref{fig:overview} reports an aggregate quality score, computed by orienting each metric so that higher is better (LPIPS, FID and relative $L_2$ error are reversed), min--max normalizing it across the methods in that panel, and averaging with equal weights; higher values indicate better reconstruction. Because metrics are normalized per task, scores are comparable only within each panel. Evaluated metrics: FFHQ (PSNR, SSIM, LPIPS, FID); MRI and microscopy (PSNR, SSIM); inverse scattering (PSNR, SSIM, relative $L_2$ error); and black hole imaging (shift-aligned and $20\,\mu\text{as}$ beam-convolved PSNR).

\paragraph{Overall results.} DiffOps achieves strong reconstruction quality across various inverse problems by choosing the applicable solver and achieves reasonable perceptual metrics or measurement fidelity with fewer diffusion functions than other benchmarks. On FFHQ, it uses few diffusion-network evaluations and gives the favorable quality--runtime trade-off shown in Fig.~\ref{fig:overview}. The pretrained prior supplies image statistics that the measurements lack, while the numerical solver enforces the observation constraints at low cost. This benefit is more pronounced in scientific imaging, where each problem has its own forward and noise model. Across these problems, DiffOps often achieves a favorable balance of image quality, measurement fidelity, and computation.

\paragraph{Operator-aware optimization on synthetic operators.} Here we compare DiffOps results on synthetic operators using FFHQ. Tab.~\ref{tab:main-ffhq} shows that DiffOps achieves better perceptual quality on Gaussian blur and HDR, usually with fewer NFEs than other benchmarks. For each problem, the pretrained FFHQ prior stays fixed under the same annealing schedule, while the inner solver changes to adapt to the different problem. For linear problems, solvers that converge to the same local optimum produce similar results, as shown by the solver ablations in Appendix~\ref{sup:ffhq-abl}. At the same time, the results show that high perceptual quality does not require a dense diffusion sampling schedule, although more sampling steps can still improve detail for some samplers, as illustrated in Appendix~\ref{sup:ffhq-abl}. 

\begin{table}[!htbp]
\centering
\footnotesize
\setlength{\tabcolsep}{3pt}
\renewcommand{\arraystretch}{0.98}
\caption{Quantitative comparison across FFHQ inverse problems, reporting reconstruction quality and diffusion-network cost. \textbf{Bold} means best; \underline{Underlined} means second best.}
\label{tab:main-ffhq}
\begin{tabular}{l cc cc cc cc cc cc c}
\toprule
& \multicolumn{2}{c}{Gauss.\ blur} & \multicolumn{2}{c}{$4\times$ SR} & \multicolumn{2}{c}{box inpaint.} & \multicolumn{2}{c}{motion blur} & \multicolumn{2}{c}{HDR} & \multicolumn{2}{c}{nonlin.\ blur} & \\
\cmidrule(lr){2-3}\cmidrule(lr){4-5}\cmidrule(lr){6-7}\cmidrule(lr){8-9}\cmidrule(lr){10-11}\cmidrule(lr){12-13}
method & LPIPS & FID & LPIPS & FID & LPIPS & FID & LPIPS & FID & LPIPS & FID & LPIPS & FID & NFE \\
\midrule
DAPS++ & .170 & \U{50.9} & \B{.170} & \B{43.8} & \B{.130} & \B{40.4} & \B{.135} & \U{38.5} & .171 & 44.4 & \U{.180} & \U{48.8} & 100 \\
\rowcolor{rowtint}
DAPS & .179 & 52.6 & .192 & 55.3 & .176 & 49.7 & \U{.137} & \B{38.1} & \U{.163} & \U{40.8} & .191 & 57.5 & 1000 \\
DPS & .285 & 73.2 & .357 & 80.9 & .259 & 75.4 & .327 & 76.8 & .284 & 77.4 & .281 & 74.2 & 1000 \\
\rowcolor{rowtint}
DDRM & .218 & 78.2 & .191 & 66.3 & .210 & 79.2 & --- & --- & --- & --- & --- & --- & 20 \\
DDNM & .216 & 57.8 & .180 & 64.5 & .146 & 50.5 & --- & --- & --- & --- & --- & --- & 100 \\
\rowcolor{rowtint}
DiffPIR & .293 & 62.7 & .269 & 55.0 & .344 & 65.6 & .257 & 50.0 & --- & --- & --- & --- & 100 \\
DCDP & \U{.169} & 54.4 & .335 & 92.0 & .202 & 48.7 & .187 & 59.3 & --- & --- & \B{.160} & \B{44.8} & --- \\
\midrule
\B{ours} & \B{.158} & \B{45.6} & \U{.175} & \U{47.5} & \U{.140} & \U{42.0} & .184 & 50.7 & \B{.156} & \B{35.9} & .209 & 54.4 & 50 \\
\emph{data step} & \multicolumn{2}{c}{\emph{spectral}} & \multicolumn{2}{c}{\emph{gradient}} & \multicolumn{2}{c}{\emph{ensemble}} & \multicolumn{2}{c}{\emph{proximal}} & \multicolumn{2}{c}{\emph{ensemble}} & \multicolumn{2}{c}{\emph{GN$\times2$}} & \\
\bottomrule
\end{tabular}
\end{table}
\begin{figure}[!htbp]
\centering
\includegraphics[width=\textwidth]{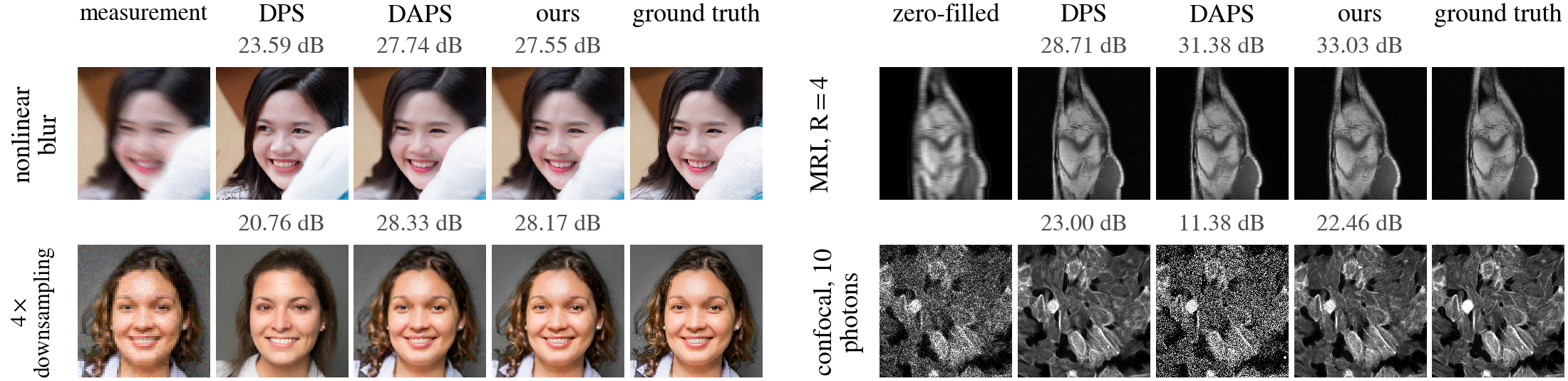}
\caption{Qualitative reconstruction across four measurement problems, with DiffOps using numerical corrections suited to their structure. Nonlinear deblurring and $4\times$ super-resolution appear on the left. MRI and $10$-photon confocal deconvolution appear on the right.}
\label{fig:qualitative}
\end{figure}

\paragraph{Nonlinear forward models.} Comparisons on nonlinear forward models demonstrate the advantage of adapting the solver to each problem, even at different diffusion rendering stages, particularly when the optimization landscape is nonconvex. As shown in Fig.~\ref{fig:qualitative}, DiffOps gives visually comparable results on nonlinear deblurring with a Gauss--Newton solver while requiring fewer NFE.

\begin{figure*}[!htbp]
\centering

\begin{minipage}[t]{0.49\textwidth}
\vspace{0pt}
\centering

\captionof{table}{Quantitative comparison on phase retrieval with benchmark methods and different inner solvers. Success requires PSNR above $20$ dB. \textbf{Bold} marks the best result within each budget.}
\label{tab:nef-results}

\footnotesize
\setlength{\tabcolsep}{2.0pt}
\renewcommand{\arraystretch}{0.90}
\resizebox{\linewidth}{!}{%
\renewcommand{\arraystretch}{1.55}
\begin{tabular}{llcccc}
\toprule
NFE & Method & Success $\uparrow$ & PSNR $\uparrow$ & LPIPS $\downarrow$ & s/img $\downarrow$ \\
\midrule
\multirow{4}{*}{1000}
& DPS & 13\% & 12.10 & 0.641 & 69.6 \\
& DAPS & 68\% & 24.24 & 0.301 & 46.8 \\
& DAPS++ & 79\% & 26.70 & 0.248 & 72.3 \\
& Ours (DR $\to$ GD) & \textbf{94\%} & \textbf{29.38} & \textbf{0.166} & \textbf{38.9} \\
\midrule
\multirow{4}{*}{100}
& Ours (DR $\to$ GD) & \textbf{74\%} & \textbf{24.66} & \textbf{0.289} & 3.92 \\
& Ours (DR) & 68\% & 20.85 & 0.402 & \textbf{3.03} \\
& Ours (GD) & 52\% & 21.40 & 0.377 & 5.71 \\
& Ours (GN) & 61\% & 22.18 & 0.363 & 64.6 \\
\bottomrule
\end{tabular}
}

\end{minipage}%
\hfill
\begin{minipage}[t]{0.49\textwidth}
\vspace{0pt}
\centering

\includegraphics[width=1\linewidth]{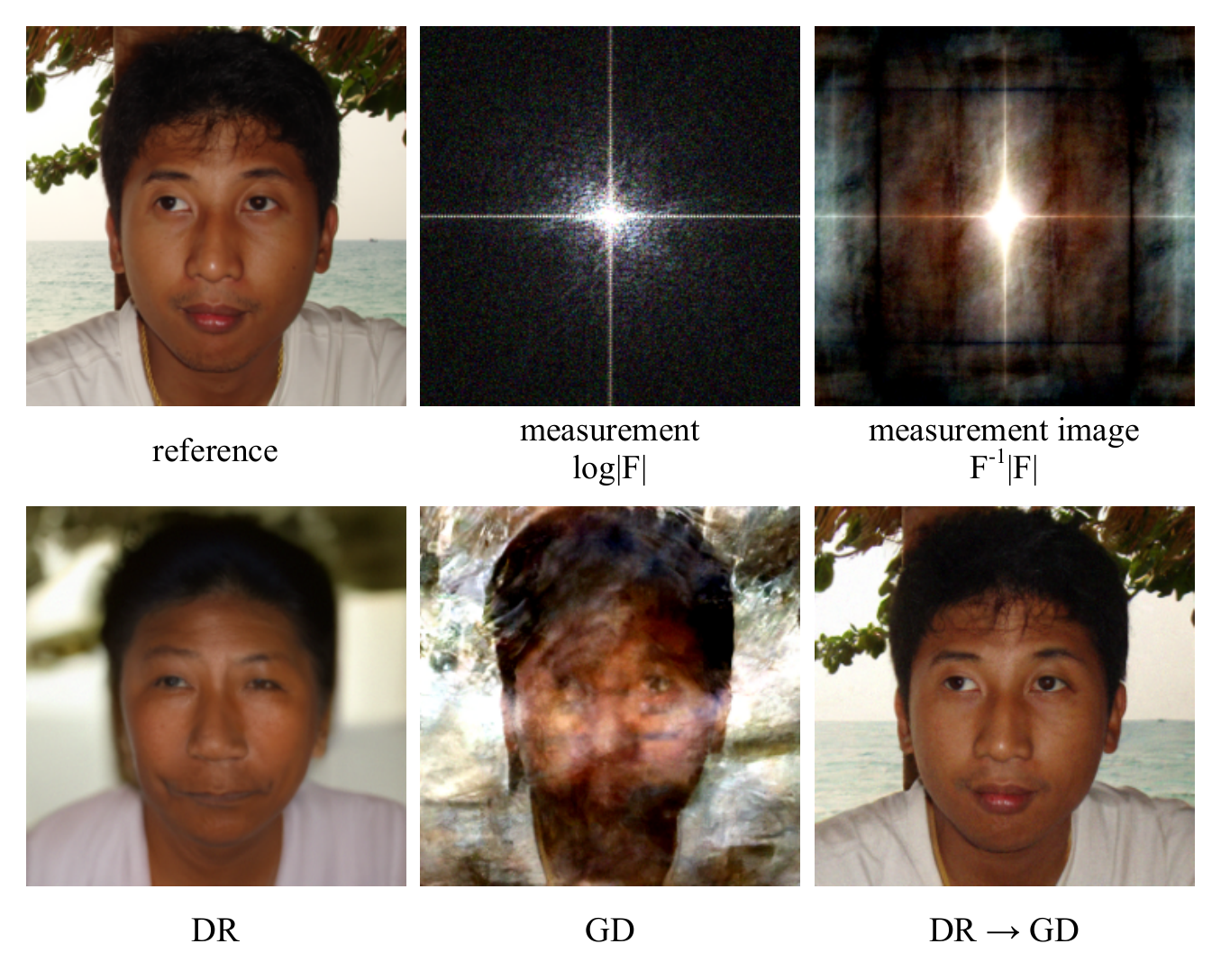}\vspace{-15pt}
\captionof{figure}{Qualitative reconstruction results on
the phase retrieval problem with different inner
solvers. The staged DR$\to$GD update recovers more facial detail in this example.}
\label{fig:nfe500-dr-gd-qual}

\end{minipage}

\end{figure*}

For Fourier phase retrieval, the main difficulty is global ambiguity. When gradient-based corrections become trapped in a local optimum, subsequent diffusion regularization provides limited guidance and may lead to reconstruction failure. We therefore use a mixed strategy that incorporates Douglas--Rachford (DR) splitting to enforce magnitude correction under the diffusion prior. However, DR alone can lose important relative-phase constraints, producing solutions that miss details present in the reference image, as shown in Fig.~\ref{fig:nfe500-dr-gd-qual}. DiffOps combines the complementary strengths of both methods: DR provides broader correction at high noise levels, while gradient-based updates provide local guidance and recover fine details at lower noise levels. Under the same NFE budget in Tab.~\ref{tab:nef-results}, our method yields the fewest failed reconstructions and the strongest reconstruction quality among all compared methods. With the diffusion budget fixed, this ablation suggests that staging complementary corrections matters more than relying on either solver alone. Additional phase-retrieval ablations are provided in Appendices~\ref{sup:ffhq} and~\ref{sup:ffhq-abl}.

\paragraph{Operator-aware optimization on scientific problems.} The scientific benchmarks include common imaging fidelity measures and verify whether the operator-aware correction carries over to image restoration when the forward physics and noise differ substantially. Tab.~\ref{tab:main-sci} shows that the benefits follow the structure of each imaging system.

In multi-coil MRI, spatially varying coil sensitivities rule out a direct Fourier-domain solve, but matrix-free Krylov iterations enforce consistency with the subsampled $k$-space data at low cost. DiffOps therefore fits this setting, applies a few conjugate-gradient (CG) updates to enforce consistency with the scanner data, and closely matches the acquired measurements. Appendix~\ref{sup:mri} gives the full comparison and the sensitivity to $\beta$ under simulated and raw measurements. As noted, scanner $k$-space measurements exhibit an estimated noise level of $\sigma_y\approx0.04$, corresponding to $\beta=1$ under our convention. In contrast, InverseBench fixes $\sigma_y=1$; matching the effective weight $\beta\sigma_y^2$ yields $\beta\approx1.6\times10^{-3}$, and we round this to $\beta=10^{-3}$.

\begin{figure}[!htbp]
\centering
\includegraphics[width=1\textwidth]{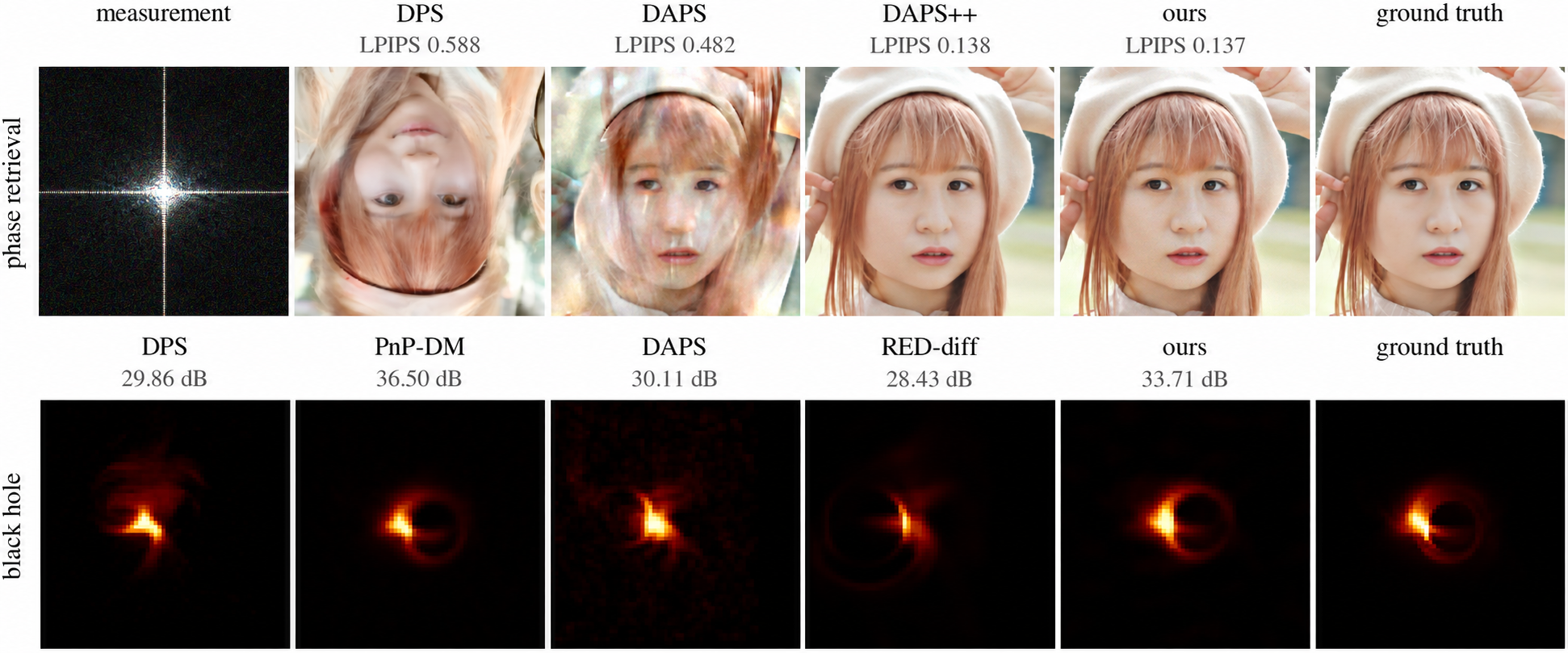}
\caption{Reconstructions for two nonconvex inverse problems: Phase retrieval uses staged DR$\to$GD corrections (top). Black-hole imaging uses L-BFGS with closure measurements (bottom). Labels give LPIPS for phase retrieval and PSNR in dB for black-hole imaging.}
\label{fig:nonconvex}
\end{figure}

Photon-limited fluorescence microscopy shows the importance of matching the statistical observation model. With an expectation-maximization (EM) step that respects Poisson statistics and nonnegativity, DiffOps lets the diffusion prior recover cellular structure from low photon counts. The confocal comparison shows that preserving spatial organization and minimizing pixelwise error can favor different methods under the same sparse measurements. The FFHQ Poisson experiments further suggest that likelihood-matched updates preserve structural detail and perceptual quality.
\begin{table}[!htbp]
\centering
\footnotesize
\setlength{\tabcolsep}{5pt}
\renewcommand{\arraystretch}{1.7}
\caption{Quantitative comparison on scientific imaging tasks, reporting reconstruction quality and measurement consistency. \textbf{Bold}: best; \underline{Underlined}: second best.}
\label{tab:main-sci}
\resizebox{\textwidth}{!}{%
\begin{tabular}{ll ccccc}
\toprule
problem & metric & DPS & DAPS & PnP-DM & RED-diff & \B{ours} \\
\midrule
MRI, $R{=}4$ raw & PSNR/SSIM/misfit & 25.69/.549/35.08 & \B{28.77}/\B{.691}/32.12 & 27.88/\U{.680}/32.27 & \U{28.74}/.626/\U{31.59} & 28.02/.661/\B{31.58} \\[3pt]
\rowcolor{rowtint}
black hole, $10\%$ & aligned/blur/$\chi^2_{\rm cp}$ & \B{25.40}/\B{32.69}/9.6 & 23.23/29.24/2.1 & \U{24.55}/\U{30.88}/\U{1.5} & 22.89/28.05/2.2 & 23.90/30.10/\B{1.3} \\[3pt]
microscopy (confocal), $10$ ph.\ & PSNR/SSIM & \U{22.44}/\U{.673} & 13.10/.295 & 14.43/.203 & \B{23.50}/.661 & 22.25/\B{.703} \\[3pt]
\rowcolor{rowtint}
FFHQ Poisson, $100$ ph.\ & PSNR/SSIM/LPIPS & 25.30/.681/.242 & 19.50/.591/.405 & 24.70/.728/.299 & \B{27.98}/\B{.800}/\U{.213} & \U{26.40}/\U{.736}/\B{.202} \\[3pt]
inverse scattering & PSNR/SSIM/rel.\ $L_2$ & 32.01/.850/.076 & 34.88/.955/.054 & 34.62/.969/.056 & \B{36.57}/\U{.981}/\B{.045} & \U{35.81}/\B{.989}/\U{.049} \\
\bottomrule
\end{tabular}}
\end{table}
In black-hole imaging with very-long-baseline interferometry, DiffOps achieves the closest physical consistency, bringing the $\chi^2$ error closest to 1. Figure~\ref{fig:nonconvex} shows the corresponding black-hole reconstructions. The quasi-Newton (L-BFGS) solver fits the nonconvex closure phases and amplitudes while keeping the solution anchored to the learned prior. Inverse scattering likewise favors different methods depending on whether spatial structure or aggregate field error matters more, as shown in Appendix~\ref{sup:scatter}. Together, these tasks show how DiffOps pairs pretrained priors with operator-aware solvers and adjusts the effort spent on measurement enforcement and diffusion sampling to each problem.

\section{Conclusion}
\label{sec-conclusion}

We introduce DiffOps, a framework that integrates pretrained diffusion priors with classical, operator-aware optimization. Its numerical correction adapts to the measurement operator and noise model, while the diffusion prior supplies information where measurements alone are insufficient. Across image restoration and scientific imaging tasks, DiffOps improves reconstruction quality, recovery reliability, or measurement consistency on most tasks while often requiring fewer diffusion evaluations. Overall, our method extends diffusion-based inverse problem solving by adapting the numerical correction strategy to the requirements of each specific problem. This flexibility may broaden the use of pretrained diffusion priors across a wider range of inverse problems and may extend to latent-space priors.

\subsection*{AI use statement}
Generative AI tools assisted with drafting and copy-editing the manuscript, searching the literature and checking the bibliography, and developing analysis and plotting code. The reported measurements come from the runs and evaluators described in the paper, not from generative AI. The authors verified the derivations, claims, citations, code outputs, and results and take responsibility for the final manuscript.

\subsection*{Ethics statement}
This work uses public datasets and previously released observations under their original terms. It collects no new human-subject data. A reconstruction may appear detailed even where measurements provide little information, because the learned prior can supply that detail. This matters when interpreting clinical or scientific images. We distinguish measurement-supported information from prior-supplied content and report data-fit quantities alongside image-quality metrics where available.

\subsection*{Reproducibility statement}
Appendix~\ref{sup:algo} describes the full outer loop and solver catalogue. Appendix~\ref{sup:math} provides the nullspace-preservation analysis, local nonlinear analyses, and synthetic illustrations supporting Section~\ref{sec-method}. Appendices~\ref{sup:ffhq} and~\ref{sup:sci} specify the data, noise, and metric conventions, and Appendix~\ref{sup:settings} lists the per-problem configurations.

\phantomsection
\pdfbookmark[1]{References}{sec:references}

\clearpage
\appendix
\phantomsection
\pdfbookmark[1]{Supplementary Material}{sec:supp}
\section*{Supplementary Material}
\setcounter{figure}{0}
\setcounter{table}{0}
\setcounter{equation}{0}
\setcounter{proposition}{0}
\setcounter{algorithm}{0}
\renewcommand{\thefigure}{S\arabic{figure}}
\renewcommand{\thetable}{S\arabic{table}}
\renewcommand{\theequation}{S\arabic{equation}}
\renewcommand{\theproposition}{S\arabic{proposition}}
\renewcommand{\thealgorithm}{S\arabic{algorithm}}
\renewcommand{\topfraction}{0.9}
\renewcommand{\bottomfraction}{0.6}
\renewcommand{\textfraction}{0.05}
\renewcommand{\floatpagefraction}{0.75}
\AddToHook{env/table/begin}{\renewcommand{\arraystretch}{0.96}\setlength{\abovecaptionskip}{7pt}}

\section{Algorithm and Interface Details}
\label{sup:algo}

\subsection{Algorithm}
\label{sup:algo-loop}

Algorithm~\ref{alg:outer} summarizes the common annealed reconstruction loop.

\begin{algorithm}[ht]
\caption{Operator-aware reconstruction for diffusion-based inverse problems.}
\label{alg:outer}
\begin{algorithmic}[1]
\REQUIRE $D_\theta$, $\mathcal A$, $F_t$, $\{\sigma_t\}_{t=1}^{T}$, solver $\mathcal S_t$
\STATE $x_T \sim \mathcal{N}(0,\sigma_T^2 I)$
\FOR{$t=T,T-1,\ldots,1$}
  \STATE $\hat x_0 \leftarrow D_\theta(x_t,\sigma_t)$ if $\sigma_t\ge\bar\sigma$, else solve the probability-flow ODE from $x_t$ \hfill (prior update)
  \STATE $x_0^\ast \leftarrow \mathcal{S}_t\!\left(F_t;\hat x_0\right)$ \hfill (measurement correction)
  \STATE $x_{t-1} \leftarrow x_0^\ast+\sigma_{t-1}\varepsilon_t$,\ \ $\varepsilon_t\sim\mathcal{N}(0,I)$,
         for $t>1$ \hfill (re-noise)
\ENDFOR
\STATE \textbf{return} $x_0^\ast$
\end{algorithmic}
\end{algorithm}

At each time step $t$, the solver restarts from the new diffusion reference, which defines a new local problem. At intermediate levels, the solver output $x_0^\ast$ therefore need not be the exact minimizer of $F_t$, because it is re-noised to $x_{t-1}\sim\mathcal N(x_0^\ast,\sigma_{t-1}^2I)$ before the next stage. An inner-solve error only shifts the mean of this Gaussian, so errors that are small relative to $\sigma_{t-1}$ barely change the distribution of $x_{t-1}$ or of any later iterate. Only the final level returns $x_0^\ast$ without re-noising, so accuracy matters most there. For $\beta>0$, this is also where the solve is easiest, since $\lambda_t=\beta/\sigma_t^2$ is largest and makes $F_t$ best conditioned, so a fixed inner budget comes closest to the minimizer. We therefore use a small, fixed number of solver steps at every level.

\subsection{Implemented numerical updates and variants}
\label{sup:algo-solvers}

Table~\ref{tab:solvers} groups the implemented updates by numerical mechanism
and gives the update that each one applies.

\paragraph{Diffusion-dependent solver scaling.} The explicit regularization term contributes curvature $\lambda_t I$, so the
diffusion noise level sets the solver parameters as well as the objective, in
whatever form each solver family requires. For example, the smooth first-order
updates use the step size $\eta=(L_{\rm data}+\lambda_t)^{-1}$ from
Table~\ref{tab:solvers}, with a backtracking line search for nonlinear
operators.

For second-order updates such as Gauss--Newton or Levenberg--Marquardt (LM)
under a Gaussian data term, let $r(x)=\mathcal A(x)-y$ denote the residual and
$J(x)=\partial\mathcal A(x)/\partial x$ its Jacobian. The damped local step solves
\begin{equation}
\Big(\tfrac{J(x)^{\mathsf T}J(x)}{\sigma_y^2}+\lambda_t I+\mu_{\mathrm{LM}}I\Big)\delta
=-\tfrac{J(x)^{\mathsf T}r(x)}{\sigma_y^2}-\lambda_t(x-\hat x_0).
\label{eq:gnstep}
\end{equation}
Here $\mu_{\mathrm{LM}}\geq0$ is the damping coefficient that stabilizes the
local solve.

For the Poisson case, we
use an expectation-maximization (EM) update based on the Poisson negative
log-likelihood (NLL), written as
\begin{equation}
x_0^\ast = \hat x_0 \odot q^{\alpha},
\end{equation}
where $\odot$ denotes elementwise multiplication and
\begin{align}
q = \frac{
\mathcal{A}^{\ast}\!\left(
\dfrac{y}{\mathcal{A}\hat x_0+c}
\right)
}{
\mathcal{A}^{\ast}\mathbf{1}+c
}
\end{align}
is the EM correction factor, with a small constant $c>0$ that
prevents division by zero. The exponent $\alpha$ is a relaxation parameter that
controls the step size, and $\alpha=1$ recovers the standard Richardson--Lucy
(RL) update~\citep{richardson1972}.

Under the diffusion constraint, we define
\begin{equation}
\Delta_t = \sqrt{\frac{1}{n}\big\| \hat x_0 \odot (q - \mathbf{1}) \big\|^2}
\end{equation}
as the trust-region radius at the current noise level $\sigma_t$, where $n$ is the number of pixels, and bound the
relaxation parameter by
\begin{equation}
\alpha \leq \frac{\gamma\sigma_t}{ \Delta_t + c}.
\end{equation}
In our experiment, we set $\gamma = 0.05$ to prevent overfitting to the noise under diffusion annealing.
\begin{table}[htbp]
\centering
\footnotesize
\renewcommand{\arraystretch}{1.65} 
\setlength{\tabcolsep}{4.5pt}
\caption{Implemented numerical updates. All iterative updates start from $x^{(0)}=\hat x_0$.}
\label{tab:solvers}

\begin{tabular}{@{}>{\raggedright\arraybackslash}p{4.2cm}>{\raggedright\arraybackslash}p{9.4cm}@{}}
\toprule
\textbf{family} & \textbf{update} \\
\midrule

\multicolumn{2}{@{}l}{\textsc{Algebraic linear solvers}} \\[-6pt]
\textbf{Spectral (Wiener)} &
$x_0^\ast=\big(\tfrac{1}{\sigma_y^2}\mathcal A^{\ast}\mathcal A+\lambda_tI\big)^{-1}
\big(\tfrac{1}{\sigma_y^2}\mathcal A^{\ast}y+\lambda_t\hat x_0\big)$,
diagonalized by the FFT \\[3pt]

\textbf{Krylov (CG)} &
CG on $\big(\tfrac{1}{\sigma_y^2}\mathcal A^{\ast}\mathcal A+\lambda_tI\big)x
=\tfrac{1}{\sigma_y^2}\mathcal A^{\ast}y+\lambda_t\hat x_0$ \\

\addlinespace[10pt]
\multicolumn{2}{@{}l}{\textsc{Deterministic optimization}} \\[-6pt]

\textbf{Gradient (Nesterov GD)} &
$x^{(k+1)}=x^{(k)}-\eta\big[\nabla\mathcal L(x^{(k)})
+\lambda_t(x^{(k)}-\hat x_0)\big]$,
$\eta=(L_{\rm data}+\lambda_t)^{-1}$ \\[3pt]

\textbf{Proximal (FISTA)} &
$x^{(k+1)}=\frac{x^{(k)}-\eta\nabla\mathcal L(x^{(k)})
+\eta\lambda_t\hat x_0}{1+\eta\lambda_t}$,
$\eta=L_{\rm data}^{-1}$, with FISTA extrapolation \\[3pt]

\textbf{Quasi-Newton (L-BFGS)} &
$x^{(k+1)}=x^{(k)}-\eta_kH_k\big[\nabla\mathcal L(x^{(k)})
+\lambda_t(x^{(k)}-\hat x_0)\big]$,
$H_k$: inverse-Hessian estimate \\[3pt]

\textbf{Gauss--Newton (LM)} &
$x^{(k+1)}=x^{(k)}+\delta$, with $\delta$ from Eq.~\ref{eq:gnstep}
at $x=x^{(k)}$ \\[3pt]

\textbf{Splitting (Douglas--Rachford, DR / ADMM)} &
alternate $\operatorname{prox}_{\eta\mathcal L}$ (a projection for magnitude data)
with $v\mapsto\frac{v+\eta\lambda_t\hat x_0}{1+\eta\lambda_t}$ \\

\addlinespace[10pt]
\multicolumn{2}{@{}l}{\textsc{Derivative-free updates}} \\[-6pt]

\textbf{Ensemble Kalman (EKI)} &
Eq.~\ref{eq:gnstep} with a tempered per-particle step around $\hat x_0$,
with $J$ estimated from forward-model evaluations \\
\bottomrule
\end{tabular}
\end{table}

\clearpage
\section{Mechanism Analyses}
\label{sup:math}

Each stage of Algorithm~\ref{alg:outer} starts from the diffusion reference,
$x^{(0)}=\hat x_0$, and approximately minimizes the local objective
\begin{equation}
F_t(x)=\mathcal L(x)+\frac{\lambda_t}{2}\|x-\hat x_0\|^2,
\qquad
\mathcal L(x)=\frac{1}{2\sigma_y^2}\|\mathcal A(x)-y\|^2,
\label{eq:sup-local}
\end{equation}
written here for a Gaussian likelihood. This appendix makes three points. For
linear operators, the two regularizations in Eq.~\ref{eq:sup-local} play
separate roles: the warm start supplies what the measurements cannot see, and
$\lambda_t$ controls the noise the correction brings into what they can see
(Appendix~\ref{sup:m2}). For nonlinear operators, the
reference keeps every local Gauss--Newton step well-posed, and the best update
depends on how much local information the operator exposes
(Appendix~\ref{sup:m6}). Two-dimensional examples illustrate both effects and
the role of the reference in choosing among equally good data fits
(Appendix~\ref{sup:synthetic}).

\subsection{Linear operators: nullspace analysis}
\label{sup:m2}

The local objective regularizes the correction in two ways: implicitly,
through the warm start $x^{(0)}=\hat x_0$, and explicitly, through the weight
$\lambda_t$. For a linear operator $\mathcal A(x)=Ax$, their roles separate.
Every image splits uniquely into a measured part and an unmeasured part,
\begin{equation}
x=x_\parallel+x_\perp,
\qquad
x_\parallel\in\mathrm{range}(A^\ast),\quad x_\perp\in\mathrm{null}(A),
\end{equation}
and the measurements see only the measured part, $Ax=Ax_\parallel$.

\begin{proposition}[The warm start supplies the unmeasured component]
\label{prop:sup-krylov}
Start from $x^{(0)}=\hat x_0$ and apply gradient descent, Nesterov
acceleration, or unpreconditioned conjugate gradients to $F_t$ with any
$\lambda_t\ge0$. Every iterate then satisfies $x^{(k)}_\perp=\hat x_{0,\perp}$.
For $\lambda_t>0$, the exact minimizer, as computed by the spectral solver,
satisfies the same identity.
\end{proposition}

\begin{proof}
Whenever $x_\perp=\hat x_{0,\perp}$, the gradient
\begin{equation}
\nabla F_t(x)=\frac{1}{\sigma_y^2}A^\ast(Ax-y)+\lambda_t\,(x_\parallel-\hat x_{0,\parallel})
\end{equation}
lies in $\mathrm{range}(A^\ast)$. Each method moves along directions built from
such gradients and, for momentum and conjugate gradients, from its earlier
steps. By induction, every step lies in $\mathrm{range}(A^\ast)$, so $x_\perp$
never changes. For the exact minimizer, $F_t$ separates into a function of
$x_\parallel$ plus $\frac{\lambda_t}{2}\|x_\perp-\hat x_{0,\perp}\|^2$, and the
second term is minimized at $x_\perp=\hat x_{0,\perp}$.
\end{proof}

The correction step therefore changes only $x_\parallel$, the part the
measurements can determine, and the warm start supplies the rest, even at
$\lambda_t=0$. The measured part, however, also carries the measurement noise.
Controlling this noise is the role of $\lambda_t$ in our design.

\begin{proposition}[Explicit regularization bounds noise amplification]
\label{prop:sup-noise}
Let $\lambda_t>0$. Adding noise $e$ to the measurements changes the minimizer
of $F_t$ by
\begin{equation}
\delta=\big(A^\ast A+\lambda_t\sigma_y^2I\big)^{-1}A^\ast e,
\qquad
\|\delta\|\le\frac{\|e\|}{2\sigma_y\sqrt{\lambda_t}} .
\end{equation}
\end{proposition}

\begin{proof}
The minimizer solves
$(A^\ast A+\lambda_t\sigma_y^2I)x=A^\ast y+\lambda_t\sigma_y^2\hat x_0$, which is
linear in $y$ and yields $\delta$. Since $\delta\in\mathrm{range}(A^\ast)$, it
leaves $x_\perp$ unchanged, as in Proposition~\ref{prop:sup-krylov}. For a
singular direction of $A$ with singular value $s>0$, let $e_s$ and
$\delta_s$ be the components of $e$ and $\delta$ along its left and right
singular vectors. Since $s^2+\lambda_t\sigma_y^2\ge2s\sigma_y\sqrt{\lambda_t}$,
\begin{equation}
|\delta_s|=\frac{s}{s^2+\lambda_t\sigma_y^2}\,|e_s|
\le\frac{|e_s|}{2\sigma_y\sqrt{\lambda_t}}.
\end{equation}
Summing $|\delta_s|^2$ over all directions gives the bound on $\|\delta\|$.
\end{proof}

This is the classical noise bound for Tikhonov
regularization~\citep{engl1996regularization,hansen1998rankdeficient}, which
here applies at every stage. Without explicit regularization, $\lambda_t=0$,
the formula for $\delta_s$ reduces to $e_s/s$, which is unbounded along weak
directions. Our
schedule $\lambda_t=\beta/\sigma_t^2$ gives the bound
$\sigma_t\|e\|/(2\sigma_y\sqrt\beta)$, so noisy measurements need $\beta>0$
(Table~\ref{tab:sr-noise-beta}; Appendix~\ref{sup:synthetic}).

\subsection{Nonlinear operators: Jacobian and curvature analysis}
\label{sup:m6}

For nonlinear $\mathcal A$, write $r(x)=\mathcal A(x)-y$ and
$J(x)=\partial\mathcal A/\partial x$. Replacing $\mathcal A(x+\delta)$ by its
linearization $\mathcal A(x)+J(x)\delta$ turns $F_t$ into a quadratic in
$\delta$, whose minimizer is the Gauss--Newton step of Eq.~\ref{eq:gnstep}
with $\mu_{\mathrm{LM}}=0$ and curvature
\begin{equation}
H_t(x)=\frac{J(x)^{\mathsf T}J(x)}{\sigma_y^2}+\lambda_t I .
\label{eq:gncurvature}
\end{equation}
Two facts follow. First, since $J^{\mathsf T}J$ is positive semidefinite, every
eigenvalue of $H_t$ is at least $\lambda_t$, so each Gauss--Newton step is
well-defined even where $J$ is rank-deficient, with condition number at most
$1+\|J(x)\|^2/(\sigma_y^2\lambda_t)$. As in the linear case, the reference
stabilizes the correction, with its strength set by the diffusion noise level
through $\lambda_t=\beta/\sigma_t^2$. Second, a gradient step uses only
$J^{\mathsf T}r$, whereas Gauss--Newton also rescales each direction by its
local curvature. This rescaling helps when the linearization is accurate over
the step and helps less when $\mathcal A$ changes quickly, so the better update
depends on the operator. The nonlinear-blur comparison in
Appendix~\ref{sup:abl-datastep} makes this choice under a fixed budget.

\paragraph{Saturated pixels in high-dynamic-range reconstruction.}
\label{sup:m7}
The clipping operator
$\mathcal A_i(x)=\mathrm{clip}\big(g(x_i-\tfrac12)+\tfrac12,0,1\big)$ acts
pixelwise, so $J$ is diagonal, with entry $g$ at unsaturated pixels and $0$ at
saturated ones. At a saturated pixel, the data gradient vanishes, as does the
penalty gradient at the start $x=\hat x_0$, so gradient and Gauss--Newton
updates leave that pixel at the reference for the whole stage. An ensemble
update instead evaluates $\mathcal A$ at finite perturbations of the
reference, and any perturbation that crosses the clipping threshold changes
the prediction. The ensemble can thus still receive a data signal at saturated
pixels, which is why high-dynamic-range reconstruction uses the ensemble
correction, although recovery of the clipped value is not guaranteed.

\subsection{Two-dimensional demonstrations}
\label{sup:synthetic}
\begin{figure}[!htbp]
\centering
\includegraphics[width=0.45\textwidth]{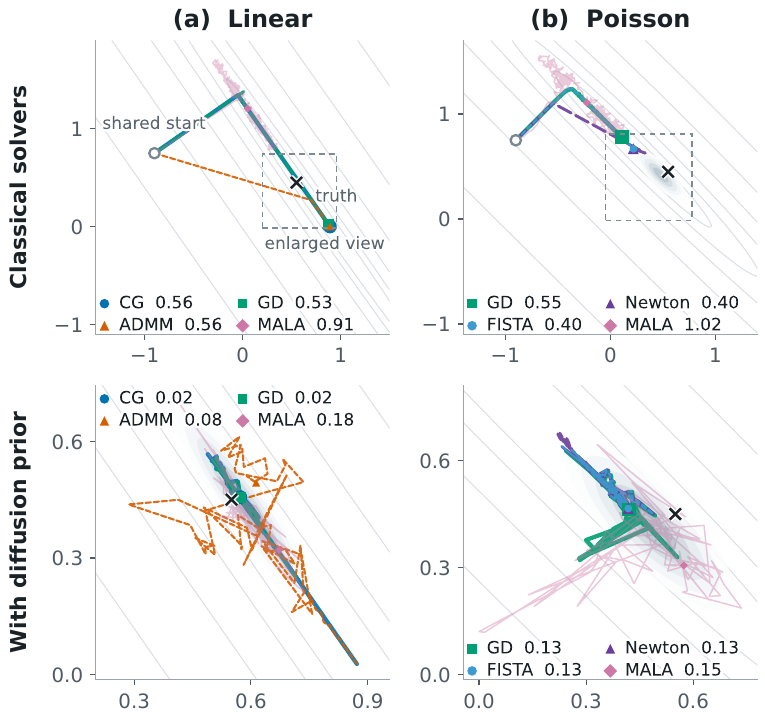}
\caption{Synthetic linear (a) and Poisson (b) problem}
\label{fig:syn-methods}
\end{figure}

\paragraph{Setup.}
To separate the mechanism from learned-denoiser error, we use a
two-dimensional prior whose conditional mean is exact, the Gaussian mixture
\begin{equation}
p_0(x)=0.35\,\mathcal{N}(x;-m,\tau^2 I)+0.65\,\mathcal{N}(x;m,\tau^2 I),
\label{eq:syn-prior}
\end{equation}
with $m=(0.55,0.45)^{\mathsf T}$, $\tau=0.12$, and truth $x_{\mathrm{true}}=m$.
The linear, Poisson, and nonconvex forward maps are
\begin{equation}
\mathcal{A}_{\mathrm{lin}}(x)=Ax,
\qquad
\mathcal{A}_{\mathrm{P}}(x)=\exp(Wx),
\qquad
\mathcal{A}_{\mathrm{nc}}(x)=\textstyle\sum_{a=\pm m}e^{-\lVert x-a\rVert^2/0.25},
\label{eq:syn-operators}
\end{equation}
where $A=Q\,\mathrm{diag}(1,0.04)\,Q^{\mathsf T}$ with $Q$ a rotation by
$35^\circ$, $W=\big[\begin{smallmatrix}1.2&1.0\\1.0&1.2\end{smallmatrix}\big]$,
and the exponential acts componentwise.

The linear and nonconvex problems observe
$y=\mathcal{A}(x_{\mathrm{true}})+0.02z$ with standard Gaussian $z$, and the
Poisson problem observes $y$ with
$50\,y_i\sim\mathrm{Poisson}(50[\mathcal{A}_{\mathrm{P}}(x_{\mathrm{true}})]_i)$.
All solvers share one measurement per problem. Annealed runs use
Algorithm~\ref{alg:outer} with $\beta=1$ and $80$ noise levels from $2$ to
$0.02$, starting from Gaussian noise. Classical runs apply the same solvers
without the reference, starting at $(-0.9,0.75)^{\mathsf T}$ for the linear and
Poisson problems and at $(-0.35,-0.05)^{\mathsf T}$ for the nonconvex problem,
and run until the iterates stabilize.

In the plots, contours show the data misfit, shading shows the posterior, and
crosses mark the truth. Numbers are endpoint errors
$\lVert x_{\mathrm{final}}-x_{\mathrm{true}}\rVert_2$; the MALA value describes
one posterior sample rather than an optimizer.

\paragraph{Linear and Poisson problems.}
In each panel of Figure~\ref{fig:syn-methods}, the top row shows the classical solvers, and the bottom row, an
enlarged view of the dashed box, shows the same solvers with the diffusion
reference; the legend values are endpoint errors. The linear operator is
invertible and has no nullspace, but its misfit contours are stretched along
the weak direction, where $A^{-1}$ amplifies noise $25$-fold. The classical CG,
ADMM, and GD runs therefore end at the noise-amplified solution, with errors of
$0.53$--$0.56$, as large as the signal itself ($\lVert m\rVert\approx0.71$).
With the reference, the same solvers end at the truth, with errors of
$0.02$--$0.08$, below the prior spread $\tau=0.12$. The Poisson problem shows
the same pattern: although its log-link objective is convex, the classical
endpoints lie $0.40$--$0.55$ from the truth, whereas the annealed optimizers end
$0.13$ away and the MALA sample $0.15$ away, at the scale of $\tau$. In both problems, the reference
improves the estimate by damping noise in measured but weakly constrained
directions.

\begin{figure}[!htbp]
\centering
\includegraphics[width=0.45\textwidth]{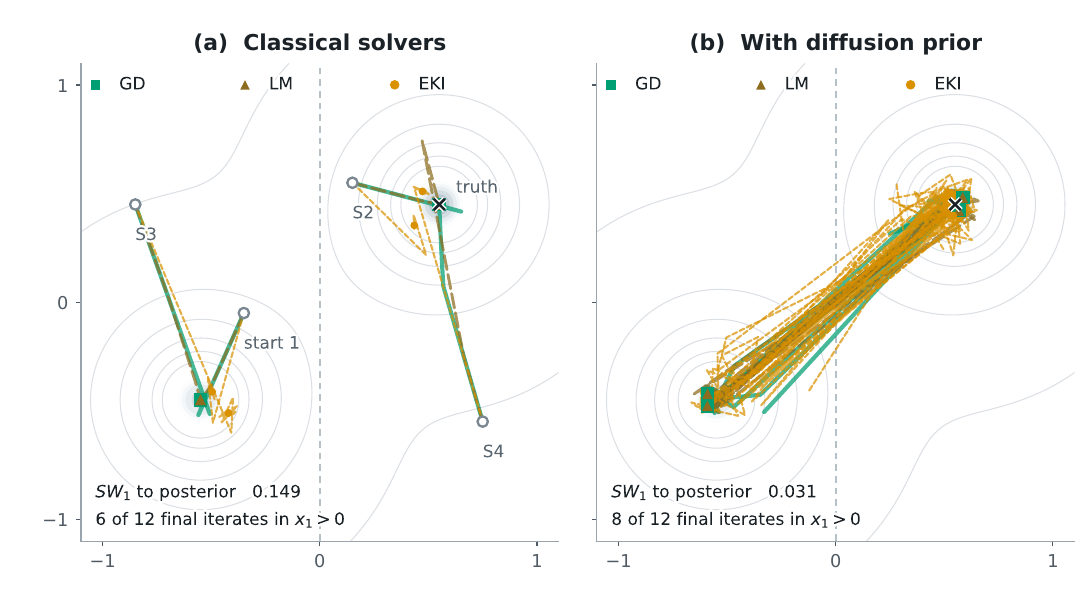}
\caption{Sensitivity to starts and annealing seeds.}
\label{fig:syn-starts}
\end{figure}

\paragraph{Nonconvex problem.}
The nonconvex operator is symmetric, $\mathcal A_{\mathrm{nc}}(x)=\mathcal
A_{\mathrm{nc}}(-x)$, so $x$ and $-x$ fit the data equally well, and only the
prior can distinguish them. The two basins in the figures are these mirrored
solutions, and the truth lies in the half-plane $x_1>0$. In Figure~\ref{fig:demo2d}, the classical solvers end with errors of $1.35$--$1.42$,
essentially the mode separation $\lVert2m\rVert\approx1.42$: they converge to
the mirror image $-m$, which fits the data perfectly but is the wrong answer.
The annealed runs end $0.03$--$0.10$ from the truth, within the prior spread.
Figure~\ref{fig:syn-starts} tests whether this outcome depends on the start,
using four starts for classical GD, LM, and EKI and four seeds for their
annealed versions. Classical endpoints follow their starting points and land
in the correct half-plane in $6$ of $12$ runs, no better than chance. Annealed
endpoints land there in $8$ of $12$ runs, close to the prior weight of $0.65$
on that basin, and their distribution is closer to the posterior, with a
sliced Wasserstein-1 distance (SW$_1$) of $0.031$ versus $0.149$. In these runs,
annealing replaces the dependence on the start with the preference of the
prior, so the measurements determine what they can and the prior supplies the
rest. 

\clearpage
\section{FFHQ Quantitative Comparison}
\label{sup:ffhq}

\begin{figure}[htbp]
\centering
\includegraphics[width=0.90\textwidth]{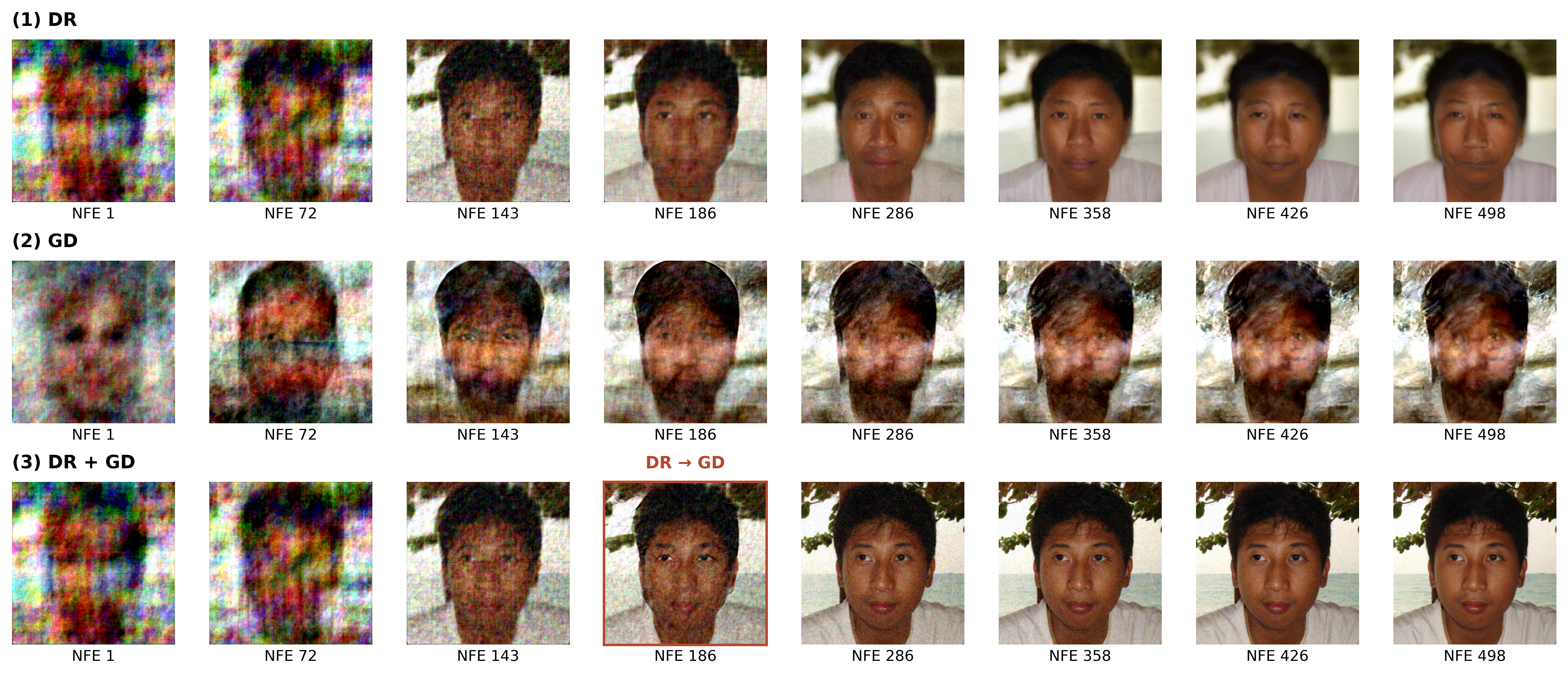}
\caption{One Fourier phase-retrieval trajectory under DR, GD, and the hybrid
DR$\rightarrow$GD correction.}
\label{fig:dr-gd-trajectory}
\end{figure}

\begin{figure}[htbp]
\centering
\includegraphics[width=0.85\textwidth]{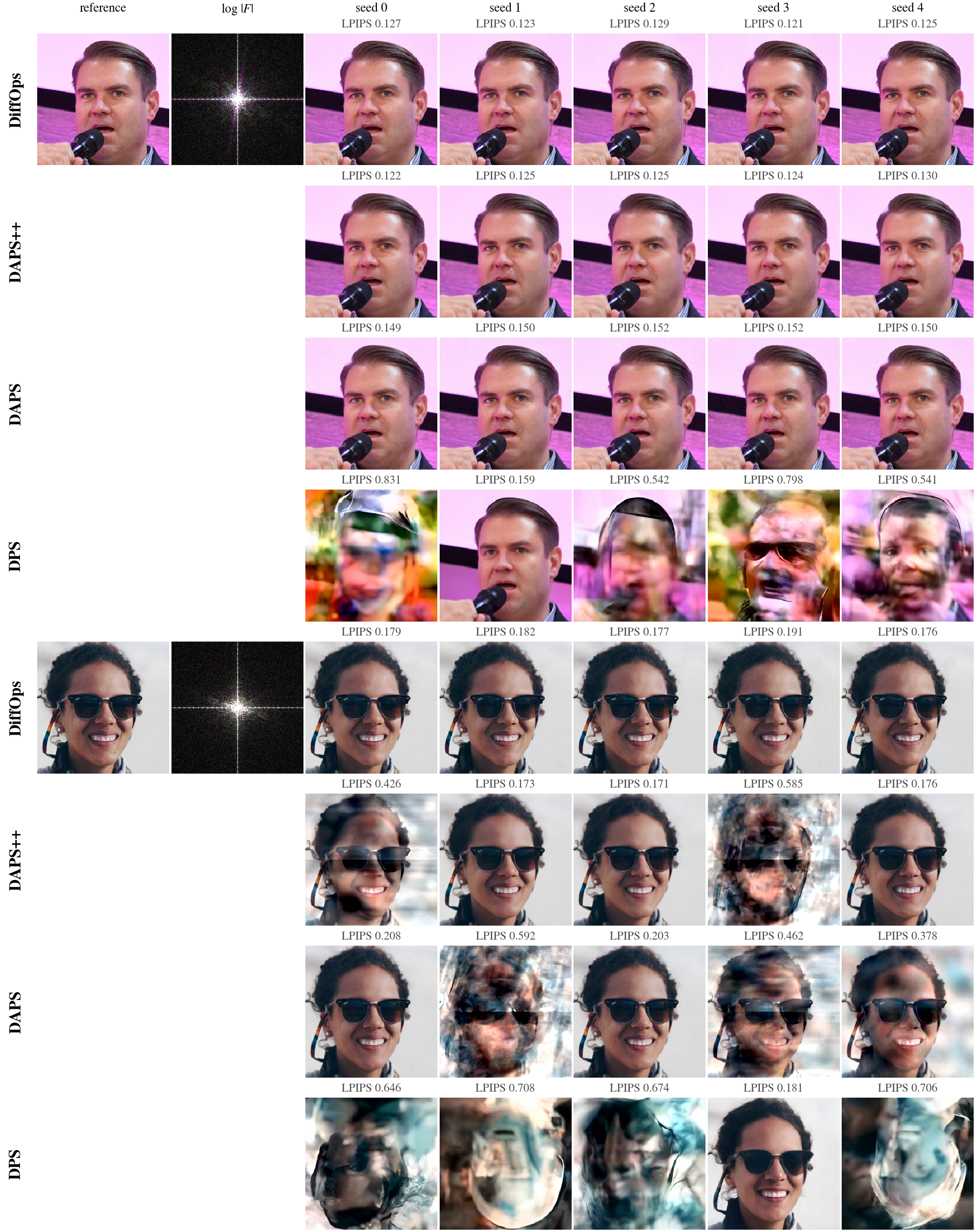}
\caption{Independent seeds on Fourier phase retrieval at the nominal
$1000$-NFE budget.}
\label{fig:draws-pr}
\end{figure}

\paragraph{Protocol.} 
The FFHQ benchmark evaluates $100$ held-out FFHQ validation images at $256\times256$ with a single pretrained FFHQ diffusion prior shared by seven degradations, each observed under Gaussian noise with $\sigma_y=0.05$ in the prior's $[-1,1]$ coordinates (on $[0,1]$ Fourier magnitudes for phase retrieval). Super-resolution, Gaussian and motion deblurring, box inpainting, and nonlinear deblurring use the standard configurations of~\citet{chung2023dps} and~\citet{zhang2024daps}. Two operators receive particular attention. Phase retrieval keeps only the Fourier magnitude, $\mathcal A(x)=|F\,Z(x)|$ with zero-padding $Z$, so its likelihood is non-convex and invariant to global phase, translation, and conjugate flip; all phase-retrieval tables report one run per image (seed 0), Figure~\ref{fig:draws-pr} is the only multi-seed result, and Figure~\ref{fig:dr-gd-trajectory} compares solvers on it. High-dynamic-range (HDR) reconstruction inverts pointwise saturation, $\mathcal A(x)=\mathrm{clip}\big(g(x-\tfrac12)+\tfrac12,0,1\big)$ on $[0,1]$ with gain $g=2$, whose Jacobian vanishes at saturated pixels, so gradient-based corrections cannot move them and a derivative-free ensemble update is used instead. We report PSNR, SSIM, and LPIPS on $[0,1]$ RGB, FID from Inception pool features over the $100$ reconstructions, and, for phase retrieval, PSNR after resolving the $180^\circ$ ambiguity and the success rate at PSNR${>}20$\,dB. Remaining settings are in Appendix~\ref{sup:settings}.
\begin{figure}[htbp]
\centering
\includegraphics[width=0.90\textwidth]{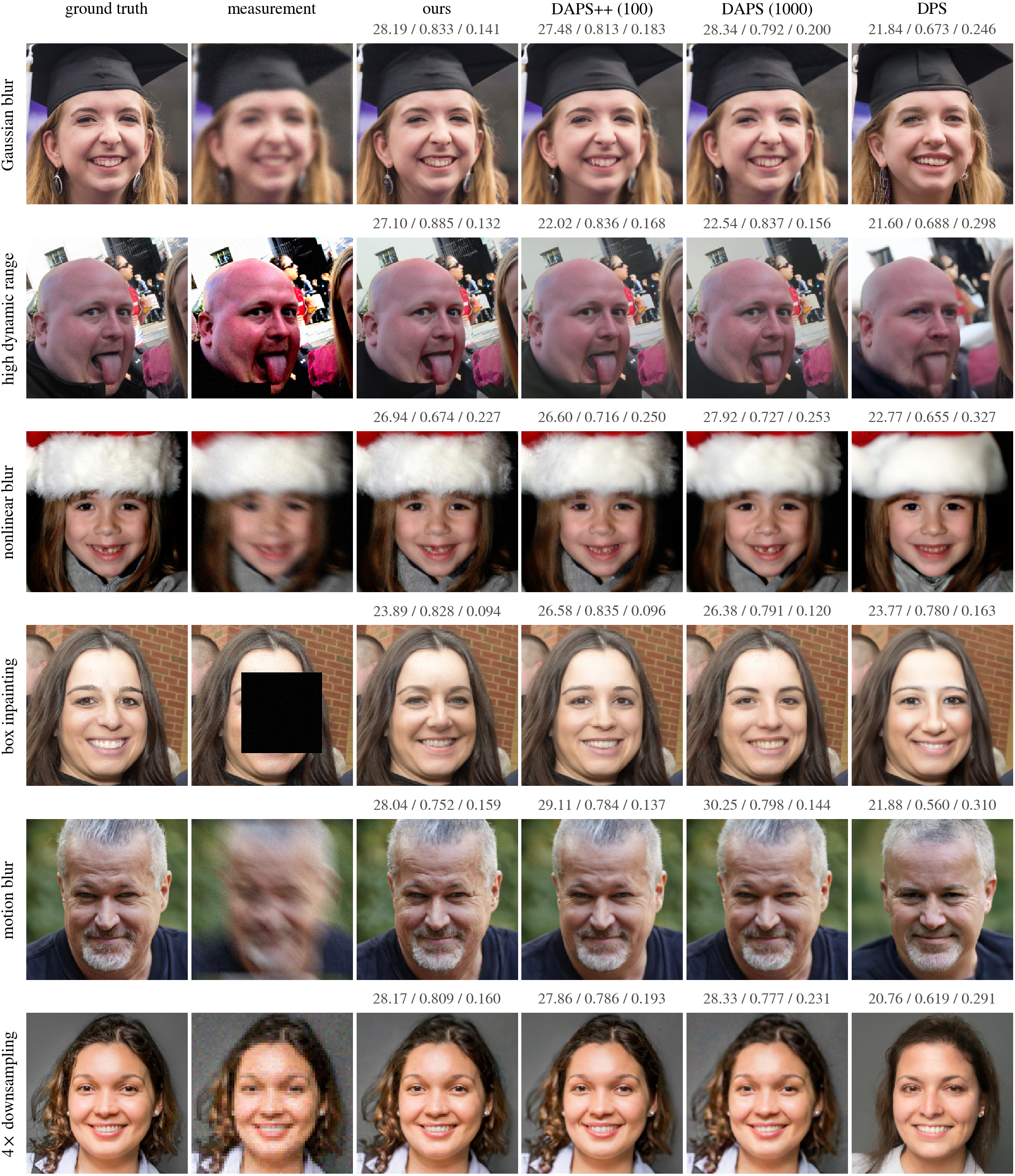}
\caption{FFHQ qualitative comparison.}
\label{fig:qual-ffhq}
\end{figure}
Figure~\ref{fig:qual-ffhq} gives the overall qualitative comparison with the
benchmark methods. At a lower NFE budget, our method remains visually
competitive across operators.

Figure~\ref{fig:dr-gd-trajectory} follows one phase-retrieval reconstruction
through the annealing schedule. At high noise, DR moves the estimate toward a
magnitude-compatible basin, and after the switch at $\sigma_t=2$, GD refines it
as the noise decreases. In this example, assigning the two solvers to these
noise regimes lets DR provide a close local estimate and GD produce a final
reconstruction that is more stable than either fixed-solver trajectory.

Figure~\ref{fig:draws-pr} shows single-run reconstructions from five independent random seeds for each method. In these examples, our method succeeds in more single runs than the competing methods, consistent with its higher success rate in Table~\ref{tab:nef-results}. Phase retrieval is prone to such failures because a run can converge to an incorrect basin, and staging DR before GD reduces this risk.

\clearpage
\section{FFHQ Ablation Studies}
\label{sup:ffhq-abl}

\subsection{Explicit regularization weight ablation}
\label{sup:abl-anchor}

The weight $\beta$ controls the relative influence of the diffusion reference and the measurement correction in each stage objective. Table~\ref{tab:rk4tree} evaluates different $\beta$ values across the FFHQ operators while keeping the solver and annealing configuration fixed.

\begin{table}[htbp]
\centering
\scriptsize
\setlength{\tabcolsep}{3pt}
\caption{Sensitivity to the explicit regularization weight $\beta$ across FFHQ
operators at $50$ NFE. Bold marks the best PSNR, SSIM, and LPIPS within each
operator.}
\label{tab:rk4tree}
\begin{tabular}{@{}llccccc@{}}
\toprule
operator & data step & $\beta$ & PSNR $\uparrow$ & SSIM $\uparrow$ & LPIPS $\downarrow$ & s/img $\downarrow$ \\
\midrule
downsampling & gradient & 0 & 25.985 $\pm$ 1.044 & 0.6088 $\pm$ 0.0303 & 0.3527 $\pm$ 0.0395 & 1.627 \\
 &  & 1 & 27.825 $\pm$ 1.586 & 0.7598 $\pm$ 0.0394 & 0.2066 $\pm$ 0.0323 & 1.647 \\
 &  & 2 & \B{28.007} $\pm$ 1.685 & \B{0.7791} $\pm$ 0.0431 & 0.1752 $\pm$ 0.0277 & 1.640 \\
 &  & 4 & 27.868 $\pm$ 1.688 & 0.7777 $\pm$ 0.0452 & \B{0.1704} $\pm$ 0.0274 & 1.640 \\
 &  & 8 & 27.511 $\pm$ 1.652 & 0.7673 $\pm$ 0.0476 & 0.1810 $\pm$ 0.0288 & 1.577 \\
 &  & 16 & 26.949 $\pm$ 1.605 & 0.7504 $\pm$ 0.0513 & 0.1992 $\pm$ 0.0310 & 1.597 \\
\addlinespace
Gaussian blur & spectral & 0 & 4.954 $\pm$ 0.324 & 0.0033 $\pm$ 0.0005 & 0.8290 $\pm$ 0.0322 & 1.503 \\
 &  & 1 & 27.616 $\pm$ 1.694 & 0.7527 $\pm$ 0.0465 & 0.1850 $\pm$ 0.0288 & 1.491 \\
 &  & 2 & \B{28.017} $\pm$ 1.760 & 0.7758 $\pm$ 0.0462 & 0.1578 $\pm$ 0.0274 & 1.497 \\
 &  & 4 & 28.005 $\pm$ 1.781 & \B{0.7780} $\pm$ 0.0468 & \B{0.1564} $\pm$ 0.0284 & 1.490 \\
 &  & 8 & 27.794 $\pm$ 1.783 & 0.7723 $\pm$ 0.0482 & 0.1644 $\pm$ 0.0299 & 1.502 \\
 &  & 16 & 27.467 $\pm$ 1.775 & 0.7625 $\pm$ 0.0500 & 0.1762 $\pm$ 0.0314 & 1.484 \\
\addlinespace
high dynamic range & ensemble & 0 & 25.598 $\pm$ 1.178 & 0.7126 $\pm$ 0.0804 & 0.2200 $\pm$ 0.0617 & 3.455 \\
 &  & 1 & 27.272 $\pm$ 1.504 & 0.8346 $\pm$ 0.0681 & 0.1614 $\pm$ 0.0496 & 3.882 \\
 &  & 2 & 27.550 $\pm$ 1.643 & 0.8439 $\pm$ 0.0698 & 0.1564 $\pm$ 0.0499 & 3.883 \\
 &  & 4 & 27.715 $\pm$ 1.775 & \B{0.8473} $\pm$ 0.0716 & \B{0.1543} $\pm$ 0.0505 & 3.939 \\
 &  & 8 & \B{27.743} $\pm$ 1.891 & 0.8447 $\pm$ 0.0731 & 0.1554 $\pm$ 0.0508 & 3.898 \\
 &  & 16 & 27.594 $\pm$ 1.982 & 0.8353 $\pm$ 0.0741 & 0.1615 $\pm$ 0.0505 & 3.893 \\
\addlinespace
motion blur & proximal & 0 & 19.503 $\pm$ 0.358 & 0.2530 $\pm$ 0.0392 & 0.5396 $\pm$ 0.0429 & 1.539 \\
 &  & 1 & 27.525 $\pm$ 1.343 & 0.7196 $\pm$ 0.0375 & 0.2241 $\pm$ 0.0299 & 1.567 \\
 &  & 2 & \B{27.995} $\pm$ 1.528 & 0.7688 $\pm$ 0.0410 & 0.1835 $\pm$ 0.0273 & 1.596 \\
 &  & 4 & 27.842 $\pm$ 1.611 & \B{0.7754} $\pm$ 0.0436 & \B{0.1749} $\pm$ 0.0277 & 1.590 \\
 &  & 8 & 27.353 $\pm$ 1.653 & 0.7650 $\pm$ 0.0470 & 0.1839 $\pm$ 0.0291 & 1.576 \\
 &  & 16 & 26.670 $\pm$ 1.673 & 0.7463 $\pm$ 0.0512 & 0.2012 $\pm$ 0.0317 & 1.580 \\
\addlinespace
inpainting & ensemble & 0 & 23.483 $\pm$ 2.137 & 0.7392 $\pm$ 0.0284 & 0.1721 $\pm$ 0.0326 & 3.360 \\
 &  & 1 & 23.649 $\pm$ 2.223 & 0.7898 $\pm$ 0.0262 & 0.1476 $\pm$ 0.0294 & 3.847 \\
 &  & 2 & 23.556 $\pm$ 2.074 & 0.8049 $\pm$ 0.0254 & 0.1403 $\pm$ 0.0276 & 3.794 \\
 &  & 4 & \B{23.650} $\pm$ 2.232 & \B{0.8102} $\pm$ 0.0270 & \B{0.1392} $\pm$ 0.0254 & 3.787 \\
 &  & 8 & 23.571 $\pm$ 2.202 & 0.8032 $\pm$ 0.0291 & 0.1478 $\pm$ 0.0250 & 3.804 \\
 &  & 16 & 23.434 $\pm$ 2.152 & 0.7864 $\pm$ 0.0328 & 0.1649 $\pm$ 0.0269 & 3.796 \\
\addlinespace
nonlinear blur & Gauss--Newton$\times2$ & 0 & 24.108 $\pm$ 2.597 & 0.4993 $\pm$ 0.1683 & 0.3548 $\pm$ 0.1338 & 30.921 \\
 &  & 1 & 26.147 $\pm$ 1.299 & 0.6511 $\pm$ 0.0389 & 0.2395 $\pm$ 0.0395 & 30.583 \\
 &  & 2 & 26.479 $\pm$ 1.409 & 0.6914 $\pm$ 0.0341 & 0.2091 $\pm$ 0.0303 & 30.725 \\
 &  & 4 & \B{26.624} $\pm$ 1.538 & 0.7226 $\pm$ 0.0385 & 0.1927 $\pm$ 0.0287 & 30.461 \\
 &  & 8 & 26.552 $\pm$ 1.620 & 0.7393 $\pm$ 0.0437 & \B{0.1892} $\pm$ 0.0298 & 30.939 \\
 &  & 16 & 26.296 $\pm$ 1.652 & \B{0.7398} $\pm$ 0.0477 & 0.1961 $\pm$ 0.0313 & 30.585 \\
\bottomrule
\end{tabular}
\end{table}

\begin{figure}[!htbp]
\centering
\includegraphics[width=0.8\textwidth]{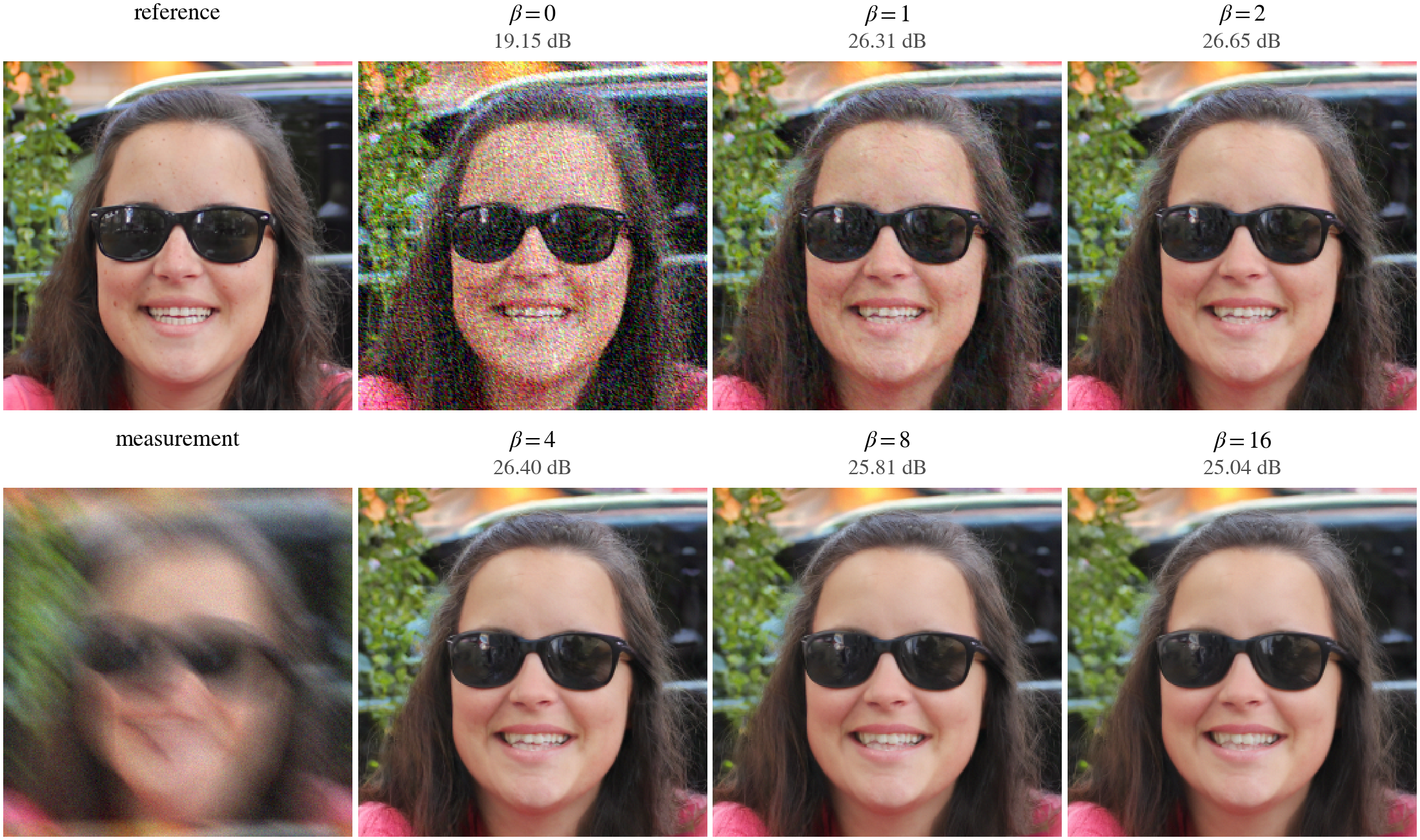}
\caption{FFHQ motion blur under different explicit regularization weights.}
\label{fig:motion-beta-grid}
\end{figure}

At \(\beta = 0\), the explicit regularization term is removed and the stage objective contains only the data-fidelity term. The solver is still initialized from the diffusion reference, so the warm start provides an implicit prior. However, at the tested FFHQ noise level, this data-only correction does not maintain reconstruction quality across the operators. The spectral solver fails because unregularized inversion amplifies measurement noise, as Proposition~\ref{prop:sup-noise} predicts. Other solvers may also overfit the noise when explicit regularization is absent, as illustrated by the motion-blur example in Figure~\ref{fig:motion-beta-grid}.

\FloatBarrier

Table~\ref{tab:sr-noise-beta} examines the effects of measurement noise and the explicit regularization weight on FFHQ downsampling. For noiseless measurements, the regularization weight has no effect, since its weight relative to the data term is $\beta\sigma_y^2/\sigma_t^2$. As the noise level increases, the data-only correction degrades and explicit regularization becomes more beneficial. The local inner updates also depend on \(\lambda_t\), as shown in Table~\ref{tab:solvers}.

\begin{table}[!htbp]
\centering
\small
\setlength{\tabcolsep}{6pt}
\caption{FFHQ $4\times$ downsampling PSNR (dB) across configured Gaussian
measurement-noise levels $\sigma_y$ and explicit regularization weights $\beta$.
Bold marks the highest PSNR in each nonzero-noise row.}
\label{tab:sr-noise-beta}
\begin{tabular}{@{}lcccccc@{}}
\toprule
$\sigma_y$ & $\beta=0$ & $\beta=1$ & $\beta=2$ & $\beta=4$ & $\beta=8$ & $\beta=16$ \\
\midrule
0    & 29.289 & 29.289 & 29.289 & 29.289 & 29.289 & 29.289 \\
0.01 & 29.128 & 29.162 & \B{29.168} & 29.154 & 29.101 & 28.989 \\
0.05 & 25.985 & 27.825 & \B{28.007} & 27.868 & 27.511 & 26.949 \\
0.1  & 21.872 & 25.999 & \B{26.622} & 26.501 & 25.971 & 25.132 \\
0.2  & 16.686 & 23.295 & \B{24.849} & 24.741 & 23.945 & 22.865 \\
0.3  & 13.613 & 22.149 & \B{23.899} & 23.557 & 22.605 & 21.480 \\
0.5  & 10.129 & 21.433 & \B{22.603} & 21.917 & 20.843 & 19.635 \\
\bottomrule
\end{tabular}
\end{table}

\subsection{Solver family and inner budget on well-conditioned problems}
\label{sup:abl-tie}

For a linear operator with a positive regularization weight, all deterministic objective-based corrections in Table~\ref{tab:tie} minimize the same strictly convex quadratic objective. Given the same diffusion reference, the inner solvers therefore produce similar reconstructions, as expected. Splitting methods instead alternate between updates for the measurement and reference terms, so with a limited number of inner iterations, their measurement correction may remain incomplete. A single gradient step also falls short on both blur operators, so an iterative data step needs a few inner steps rather than one.

\begin{table}[htbp]
\centering
\small
\caption{Solver comparison on linear FFHQ operators at $50$ NFE.}
\label{tab:tie}
\setlength{\tabcolsep}{3.5pt}
\begin{tabular}{l cc@{\hskip 1em} cc@{\hskip 1em} cc@{\hskip 1em} cc}
\toprule
& \multicolumn{2}{c}{Gaussian blur} & \multicolumn{2}{c}{motion blur}
& \multicolumn{2}{c}{$4\times$ downsampling} & \multicolumn{2}{c}{box inpainting} \\
data step & PSNR $\uparrow$ & LPIPS $\downarrow$ & PSNR $\uparrow$ & LPIPS $\downarrow$ & PSNR $\uparrow$ & LPIPS $\downarrow$ & PSNR $\uparrow$ & LPIPS $\downarrow$ \\
\midrule
\multicolumn{9}{l}{\emph{deterministic objective-based methods}} \\
L-BFGS & 28.0484 & 0.1578 & 27.7882 & 0.1869 & 28.0068 & 0.1752 & 23.6643 & 0.1565 \\
Krylov & 28.0410 & 0.1579 & 27.7722 & 0.1872 & 28.0067 & 0.1752 & 23.6643 & 0.1565 \\
proximal (FISTA) & \B{28.1227} & 0.1587 & \B{27.9950} & \B{0.1835} & 28.0067 & 0.1752 & 23.6643 & 0.1565 \\
IRLS & 28.0178 & \B{0.1575} & 27.7623 & 0.1862 & 28.0042 & 0.1751 & 23.6643 & 0.1565 \\
projected gradient & 28.0720 & 0.1589 & 27.7513 & 0.1925 & 28.0085 & 0.1755 & 23.6638 & 0.1568 \\
Newton & 28.0169 & 0.1578 & 27.7533 & 0.1873 & 28.0067 & 0.1752 & 23.6643 & 0.1565 \\
Gauss--Newton & 28.0168 & 0.1578 & 27.7532 & 0.1873 & 28.0068 & 0.1752 & \B{23.6644} & 0.1565 \\
spectral (Wiener) & 28.0167 & 0.1578 & 27.7532 & 0.1873 & --- & --- & --- & --- \\
gradient & 28.0611 & 0.1589 & 27.8304 & 0.1889 & 28.0068 & 0.1752 & 23.6643 & 0.1565 \\
\midrule
\multicolumn{9}{l}{\emph{distinct finite-budget outputs}} \\
splitting (DR) & 27.3755 & 0.1786 & 27.2902 & 0.1910 & 27.5228 & 0.1790 & 23.2118 & 0.1908 \\
splitting (ADMM) & 27.3489 & 0.1795 & 27.2697 & 0.1915 & 27.4948 & 0.1798 & 23.1937 & 0.1926 \\
ensemble Kalman & 26.9790 & 0.1888 & 19.4748 & 0.3839 & 26.6533 & 0.2031 & 23.5555 & \B{0.1403} \\
Langevin & 26.6689 & 0.1949 & 24.1799 & 0.2577 & 25.6506 & 0.2288 & 23.2874 & 0.1576 \\
one gradient step & 26.4677 & 0.2025 & 22.5992 & 0.2998 & \B{28.0599} & \B{0.1737} & --- & --- \\
\bottomrule
\end{tabular}
\end{table}

\subsection{Nonlinear correction under local structure and ambiguity}
\label{sup:abl-datastep}

\begin{figure}[htbp]
\centering
\includegraphics[width=0.75\textwidth]{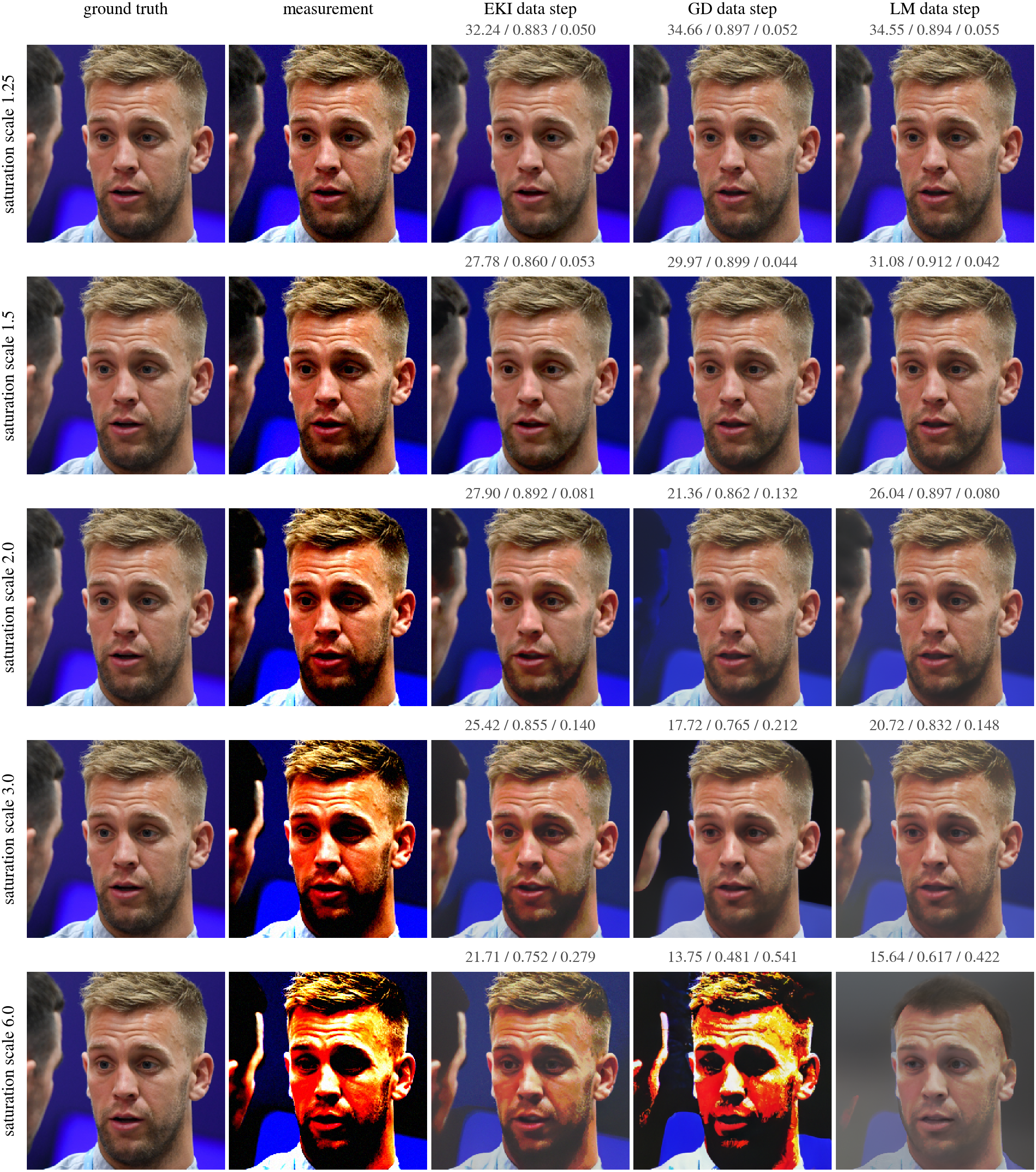}
\caption{HDR reconstruction at different saturation levels.}
\label{fig:hdr-ladder}
\end{figure}

Table~\ref{tab:ffhq-matters} compares data-step solvers on the nonlinear FFHQ operators. The best solver depends on the operator: the ensemble Kalman update performs best for HDR reconstruction, Gauss--Newton for nonlinear blur, and the mixed DR$\to$GD scheme for phase retrieval. Figure~\ref{fig:hdr-ladder} varies the clipping gain for a single HDR image. Gradient-based and LM corrections perform well under mild saturation, but their quality decreases as stronger clipping pushes more pixels into the zero-gradient region. In this example, the ensemble correction remains more stable under strong saturation, because its ensemble covariance still provides an informative correction direction.

\begin{table}[htbp]
\centering
\footnotesize
\setlength{\tabcolsep}{3.2pt}
\caption{Solver comparison on nonlinear FFHQ operators at $100$ NFE.}
\label{tab:ffhq-matters}
\resizebox{\textwidth}{!}{%
\begin{tabular}{lcc@{\hskip 1.2em}cc@{\hskip 1.2em}cc}
\toprule
& \multicolumn{2}{c}{high dynamic range} & \multicolumn{2}{c}{nonlinear blur}
& \multicolumn{2}{c}{Fourier phase retrieval} \\
data step & PSNR $\uparrow$ & SSIM $\uparrow$ / LPIPS $\downarrow$ & PSNR $\uparrow$ & SSIM $\uparrow$ / LPIPS $\downarrow$ & success $\uparrow$ & PSNR $\uparrow$ / LPIPS $\downarrow$ \\
\midrule
ensemble Kalman & \B{26.97} & \B{.842} / \B{.166} & 24.70 & .682 / .216 & --- & --- \\
projected gradient & 25.80 & .818 / .185 & 24.04 & .587 / .325 & --- & --- \\
Gauss--Newton & 26.09 & .825 / .172 & \B{26.23} & \B{.690} / \B{.210} & $61\%$ & 22.18/.363 \\
L-BFGS & 26.07 & .825 / .172 & 21.99 & .621 / .318 & --- & --- \\
Newton & 26.03 & .824 / .172 & --- & --- & --- & --- \\
gradient & 25.41 & .813 / .190 & 23.99 & .583 / .327 & $52\%$ & 21.40/.377 \\
splitting (DR) & --- & --- & --- & --- & 68\% & 20.85/.402 \\
mixed (DR $\to$ GD) & --- & --- & --- & --- & \B{74\%} & \B{24.66}/\B{.289}  \\
\bottomrule
\end{tabular}}
\end{table}

These results support matching the data-step solver to the measurement operator.

\subsection{More results on super-resolution}
\label{sup:abl-sr}

\begin{figure}[!htbp]
\centering
\includegraphics[width=0.8\textwidth]{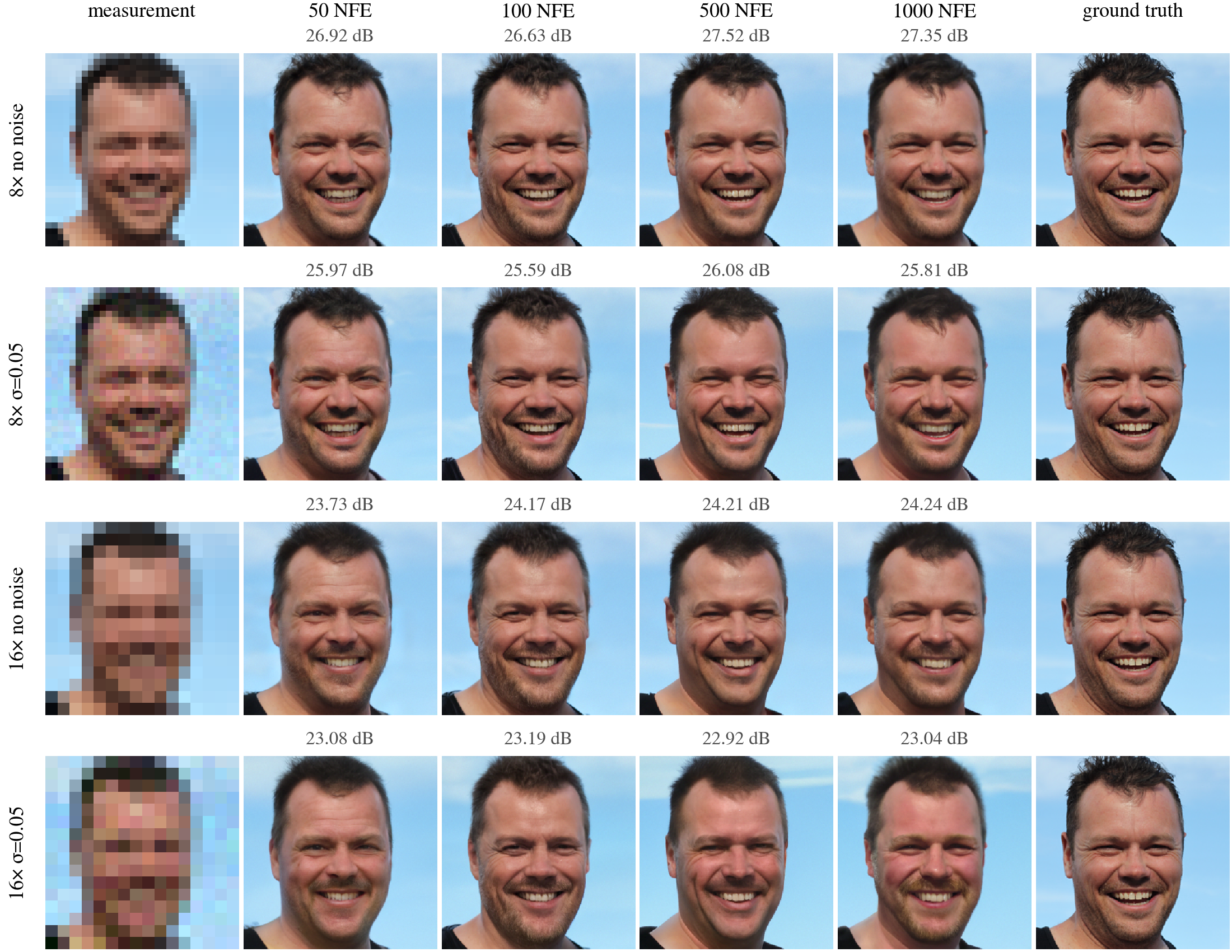}
\caption{FFHQ $8\times$ and $16\times$ bicubic super-resolution across NFE budgets.}
\label{fig:sr-nfe}
\end{figure}

We further test FFHQ super-resolution under the more challenging $8\times$ and
$16\times$ bicubic downsampling operators, with and without Gaussian measurement
noise $\sigma_y=0.05$, across the NFE budgets in Table~\ref{tab:sr-nfe} and
Figure~\ref{fig:sr-nfe}. Increasing the NFE changes the results little, and
with noise it slightly lowers PSNR.

\begin{table}[!htbp]
\centering
\scriptsize
\renewcommand{\arraystretch}{0.88}
\setlength{\tabcolsep}{2.5pt}
\caption{FFHQ $8\times$ and $16\times$ super-resolution across NFE budgets.}
\label{tab:sr-nfe}
\begin{tabular}{@{}llrccc@{}}
\toprule
scale & $\sigma_y$ & NFE & PSNR $\uparrow$ & SSIM $\uparrow$ & LPIPS $\downarrow$ \\
\midrule
$8\times$ & 0 & 50 & 25.822 & 0.7142 & 0.2023 \\
 & & 100 & 25.813 & 0.7156 & 0.1962 \\
 & & 500 & 25.939 & 0.7269 & 0.1909 \\
 & & 1000 & 25.899 & 0.7274 & 0.1932 \\
\addlinespace
$8\times$ & 0.05 & 50 & 24.921 & 0.6836 & 0.2541 \\
 & & 100 & 24.851 & 0.6825 & 0.2470 \\
 & & 500 & 24.718 & 0.6858 & 0.2455 \\
 & & 1000 & 24.525 & 0.6827 & 0.2527 \\
\addlinespace
$16\times$ & 0 & 50 & 22.629 & 0.6194 & 0.2983 \\
 & & 100 & 22.622 & 0.6201 & 0.2899 \\
 & & 500 & 22.486 & 0.6218 & 0.2851 \\
 & & 1000 & 22.271 & 0.6175 & 0.2918 \\
\addlinespace
$16\times$ & 0.05 & 50 & 21.980 & 0.6004 & 0.3301 \\
 & & 100 & 21.908 & 0.5987 & 0.3248 \\
 & & 500 & 21.542 & 0.5905 & 0.3328 \\
 & & 1000 & 21.156 & 0.5813 & 0.3440 \\
\bottomrule
\end{tabular}
\end{table}
\clearpage
\section{Scientific Imaging Study}
\label{sup:sci}

The multi-coil MRI, black-hole, and inverse-scattering studies adopt the forward models, data, and test splits of InverseBench~\citep{zheng2025inversebench}, and the Poisson study builds on public fluorescence-microscopy resources. Each protocol summarizes the structure of the forward operator $\mathcal A$ that determines the choice of data step.

\subsection{Multi-coil magnetic resonance imaging
(MRI, fourfold acceleration)}
\label{sup:mri}

\paragraph{Protocol.}
The benchmark uses the InverseBench compressed-sensing setting on $96$ fastMRI knee slices~\citep{zbontar2018fastmri} at $320\times320$, with fourfold random phase-encode undersampling and an $8\%$ auto-calibration block. The forward operator $\mathcal A(x)=(PFS_jx)_{j=1}^{J}$ applies coil sensitivity maps $S_j$, a two-dimensional Fourier transform $F$, and a sampling mask $P$. It is linear and complex-valued and is available matrix-free through FFTs, but the spatially varying $S_j$ prevent the diagonalization a spectral solver requires, so the data step solves the normal equations of $F_t$ in $\mathcal A^\ast\mathcal A$ by conjugate gradients. The simulated and raw conditions share the slices, maps, mask, and operator and differ only in the origin of $y$: simulated data are generated noiselessly by $\mathcal A$, whereas raw data consist of stored scanner $k$-space measurements with an estimated noise level of $\sigma_y \approx 0.04$. We would therefore set $\beta=1$ in this setting; however, to match the $\sigma_y=1$ setting used in InverseBench, we instead set $\beta=0.001$. We report PSNR and SSIM on magnitude images with a per-image dynamic range, paired over the same $96$ slices, together with the data misfit $\|\mathcal A(\hat x)-y\|_2$. Remaining settings are in Appendix~\ref{sup:settings}.

\begin{figure}[!htbp]
\centering
\begin{minipage}[c]{0.075\textwidth}%
  \centering\rotatebox[origin=c]{90}{\footnotesize simulated}%
\end{minipage}%
\begin{minipage}[c]{0.925\textwidth}%
  \includegraphics[width=\linewidth]{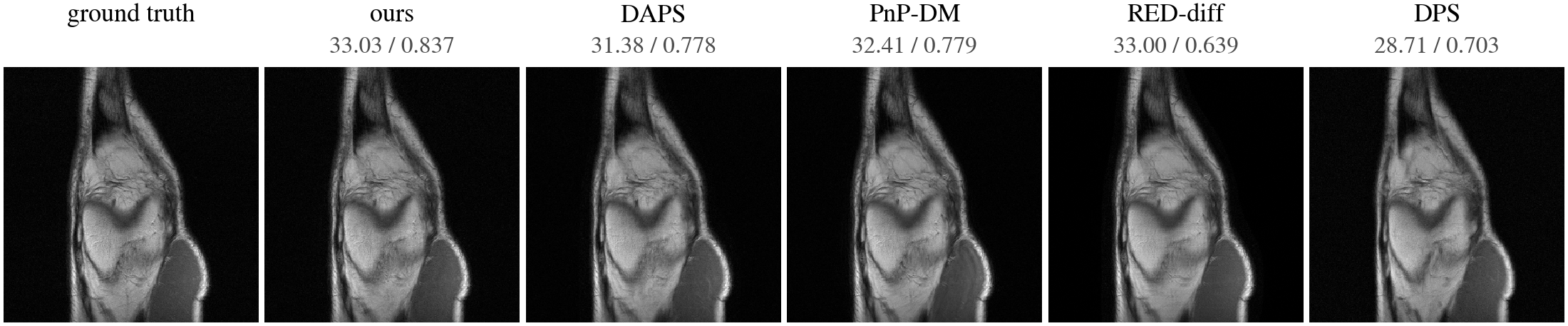}%
\end{minipage}
\par\vspace{4pt}%
\begin{minipage}[c]{0.075\textwidth}%
  \centering\rotatebox[origin=c]{90}{\footnotesize raw}%
\end{minipage}%
\begin{minipage}[c]{0.925\textwidth}%
  \includegraphics[width=\linewidth]{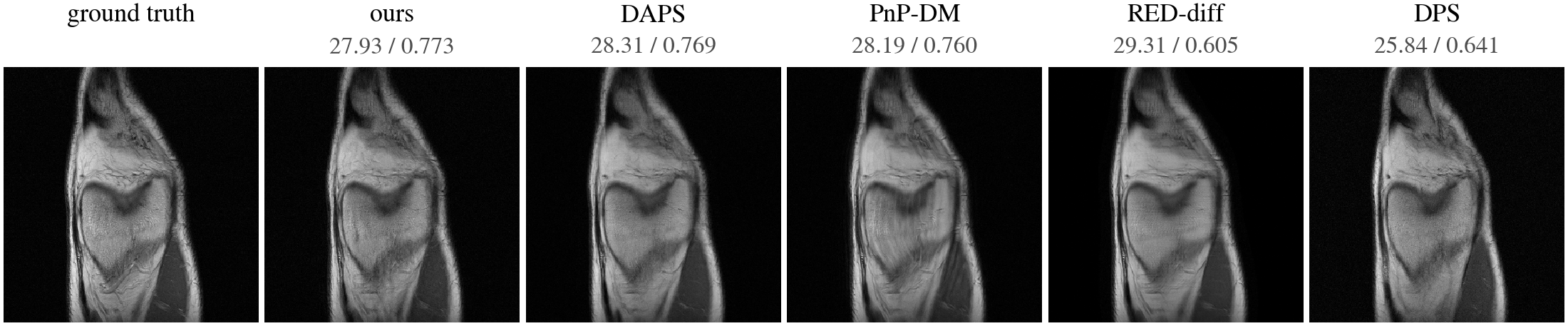}%
\end{minipage}
\caption{MRI reconstruction from simulated and raw k-space.}
\label{fig:qual-mri}
\end{figure}

\begin{table}[htbp]
\centering
\small
\caption{MRI reconstruction with simulated and raw measurements.}
\label{tab:mri}
\begin{tabular}{lcccc}
\toprule
method & PSNR $\uparrow$ & SSIM $\uparrow$ & misfit $\downarrow$ & s/img $\downarrow$ \\
\midrule
\multicolumn{5}{l}{\emph{simulated measurements}} \\
DAPS & 31.50 & 0.763 & 1.530 & 115.5 \\
PnP-DM & 31.49 & 0.779 & 4.699 & 182.5 \\
RED-diff & 29.28 & 0.733 & 0.509 & 45.2 \\
$\ell_1$-wavelet & 27.78 & 0.644 & 3.268 & 8.0 \\
DPS & 25.71 & 0.617 & 9.896 & 89.0 \\
\cmidrule(lr){1-5}
\B{ours} (CG$\times$20, $\beta{=}0$) & \B{31.85} & \B{0.784} & \B{0.112} & \B{4.9} \\
\midrule
\multicolumn{5}{l}{\emph{raw scanner measurements}} \\
DAPS & \B{28.77} & \B{0.691} & 32.115 & 125.4 \\
RED-diff & 28.74 & 0.626 & 31.592 & 45.2 \\
PnP-DM & 27.88 & 0.680 & 32.266 & 209.5 \\
$\ell_1$-wavelet & 26.47 & 0.598 & 31.601 & 7.7 \\
DPS & 25.69 & 0.549 & 35.084 & 88.7 \\
\cmidrule(lr){1-5}
\B{ours} (CG$\times$2, $\beta{=}10^{-3}$) & 28.02 & 0.661 & \B{31.579} & \B{4.7} \\
\bottomrule
\end{tabular}
\end{table}
\paragraph{Model accuracy and correction depth.} Figure~\ref{fig:qual-mri} and Table~\ref{tab:mri} compare reconstructions from simulated and raw measurements. For simulated noiseless data, the forward operator exactly matches the data-generation process. The measurement term is therefore reliable, and a deep Krylov correction with weak explicit regularization can recover more information without fitting noise. For raw scanner data, the same operator only approximates the acquisition, and calibration errors, coil-model errors, and unmodeled physical effects remain in the residual. A deep correction with weak explicit regularization may therefore fit model mismatch rather than signal, whereas a shallower correction with stronger explicit regularization preserves more of the diffusion reference. Table~\ref{tab:mri-abl} varies the correction depth and the explicit regularization weight under both conditions. The preferred settings differ between simulated and raw data, suggesting that the correction depth and regularization weight depend not only on the operator class but also on how accurately the measurement model represents the acquired data.
\begin{table}[htbp]
\centering
\caption{MRI sensitivity to correction depth and explicit regularization weight.}
\label{tab:mri-abl}
\scriptsize
\setlength{\tabcolsep}{3pt}
\begin{tabular}{@{}llccccc c@{}}
\toprule
condition & CG it. & $\beta$ & PSNR $\uparrow$ & SSIM $\uparrow$ & relative $L_2$ $\downarrow$ & data RMSE $\downarrow$ & s/img $\downarrow$ \\
\midrule
simulated & 20 & $0$ & \B{31.846} $\pm$ 1.902 & 0.7838 $\pm$ 0.0784 & 0.1178 $\pm$ 0.0376 & 0.000130 $\pm$ 0.000036 & 4.908 $\pm$ 0.083 \\
 &  & $10^{-3}$ & 30.560 $\pm$ 1.750 & 0.7332 $\pm$ 0.0830 & 0.1356 $\pm$ 0.0394 & 0.001074 $\pm$ 0.000246 & 4.912 $\pm$ 0.347 \\
 &  & $10^{-2}$ & 28.986 $\pm$ 1.567 & 0.6632 $\pm$ 0.0909 & 0.1611 $\pm$ 0.0410 & 0.003801 $\pm$ 0.000847 & 4.823 $\pm$ 0.083 \\
\addlinespace
 & 2 & $0$ & \B{29.653} $\pm$ 1.659 & 0.7040 $\pm$ 0.0862 & 0.1498 $\pm$ 0.0406 & 0.001413 $\pm$ 0.000353 & 3.778 $\pm$ 0.076 \\
 &  & $10^{-3}$ & 29.372 $\pm$ 2.154 & 0.6973 $\pm$ 0.0869 & 0.1571 $\pm$ 0.0611 & 0.001598 $\pm$ 0.000386 & 4.610 $\pm$ 0.106 \\
 &  & $10^{-2}$ & 28.673 $\pm$ 1.522 & 0.6557 $\pm$ 0.0914 & 0.1666 $\pm$ 0.0406 & 0.003851 $\pm$ 0.000855 & 3.789 $\pm$ 0.077 \\
\addlinespace
raw & 20 & $0$ & 16.994 $\pm$ 4.788 & 0.1893 $\pm$ 0.1310 & 0.7707 $\pm$ 0.4731 & 0.017534 $\pm$ 0.008620 & 4.944 $\pm$ 0.358 \\
 &  & $10^{-3}$ & 26.700 $\pm$ 2.929 & 0.5800 $\pm$ 0.1752 & 0.2241 $\pm$ 0.1041 & 0.017840 $\pm$ 0.008719 & 4.894 $\pm$ 0.095 \\
 &  & $10^{-2}$ & \B{27.773} $\pm$ 1.612 & 0.6442 $\pm$ 0.1037 & 0.1850 $\pm$ 0.0481 & 0.018480 $\pm$ 0.008808 & 4.850 $\pm$ 0.079 \\
\addlinespace
 & 2 & $0$ & 27.943 $\pm$ 1.784 & 0.6562 $\pm$ 0.1121 & 0.1832 $\pm$ 0.0555 & 0.017988 $\pm$ 0.008791 & 3.811 $\pm$ 0.080 \\
 &  & $10^{-3}$ & \B{28.015} $\pm$ 1.613 & 0.6608 $\pm$ 0.1071 & 0.1803 $\pm$ 0.0470 & 0.018017 $\pm$ 0.008795 & 4.666 $\pm$ 0.545 \\
 &  & $10^{-2}$ & 27.619 $\pm$ 1.565 & 0.6420 $\pm$ 0.1005 & 0.1879 $\pm$ 0.0478 & 0.018498 $\pm$ 0.008812 & 3.768 $\pm$ 0.266 \\
\bottomrule
\end{tabular}
\end{table}

\subsection{Black-hole interferometric imaging}
\label{sup:bh}

\paragraph{Protocol.}
The benchmark follows the InverseBench black-hole setting, with $100$ synthetic $64\times64$ test images observed on a reference Event Horizon Telescope array~\citep{eht2019m87,eht2019imaging} over $3\%$, $10\%$, or $100\%$ of its observation time. Each telescope pair samples one spatial-frequency component of the image, corrupted by station-dependent gain and phase errors and by thermal noise. Following~\citet{chael2018ehtim}, the forward operator returns quantities in which the station errors cancel, $\mathcal A(x)=(\mathcal A_{\rm cp}(x),\mathcal A_{\rm lca}(x),\mathcal A_{\rm flux}(x))$, namely closure phases of visibility triples, log closure amplitudes of visibility quadruples, and total flux. These are nonlinear functions of a sparse set of Fourier samples, so the $\chi^2$ likelihood is non-convex, has translation and other ambiguities, and admits no normal-equation or spectral solve. It is, however, differentiable, so the data step uses L-BFGS, which builds curvature information from gradients alone. Because closure quantities are translation-invariant, image quality is measured by PSNR after sub-pixel translation alignment and by blur-PSNR after convolving the aligned reconstruction and target with a $20\,\mu$as beam, while data fit is measured by the normalized closure-phase and log-closure-amplitude $\chi^2$, with $1$ denoting the expected noise-level fit. Remaining settings are in Appendix~\ref{sup:settings}.

\begin{figure}[htbp]
\centering
\includegraphics[width=\textwidth]{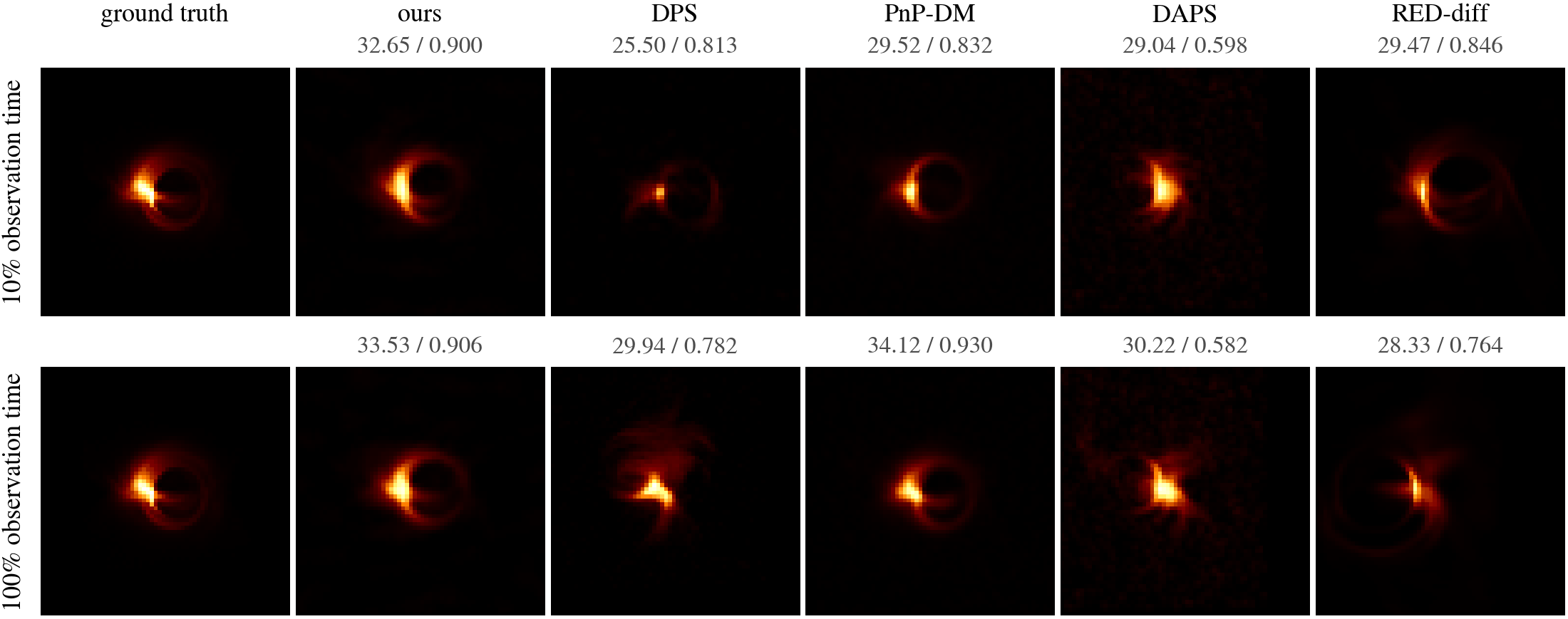}
\caption{Black-hole reconstruction at two observation coverage levels.}
\label{fig:qual-bh}
\end{figure}

\begin{table}[htbp]
\centering
\caption{Black-hole reconstruction across observation coverage levels.}
\label{tab:bh}
\footnotesize
\setlength{\tabcolsep}{3.5pt}
\begin{tabular}{lcccccccccc}
\toprule
method & \multicolumn{3}{c}{3\%} & \multicolumn{3}{c}{10\%} & \multicolumn{3}{c}{100\%} & s/img \\
 & aligned & blur-20 & $\chi^2_{\rm cp}/\chi^2_{\rm lca}$ & aligned & blur-20 & $\chi^2_{\rm cp}/\chi^2_{\rm lca}$ & aligned & blur-20 & $\chi^2_{\rm cp}/\chi^2_{\rm lca}$ & \\
\midrule
DPS & \B{25.01} & \B{32.34} & 6.7/3.2 & \B{25.40} & \B{32.69} & 9.6/6.0 & \B{26.58} & \B{34.82} & 19.4/5.6 & 24.9 \\
PnP-DM & 24.09 & 30.24 & 2.3/1.7 & 24.55 & 30.88 & 1.5/1.4 & 26.03 & 32.76 & 1.3/1.2 & 80.7 \\
DAPS & 23.34 & 29.49 & 2.0/1.6 & 23.23 & 29.24 & 2.1/5.4 & 24.94 & 31.45 & 1.7/1.4 & 10.1 \\
RED-diff & 20.70 & 26.06 & 6.1/8.8 & 22.89 & 28.05 & 2.2/4.6 & 23.93 & 29.40 & 1.8/2.2 & 15.5 \\
\midrule
\B{ours} & 24.05 & 30.26 & 0.9/0.6 & 23.90 & 30.10 & 1.3/0.9 & 24.69 & 30.94 & 1.5/1.1 & 2.8 \\
\bottomrule
\end{tabular}
\vspace{2pt}
\end{table}

\paragraph{Image quality and measurement fidelity.}
Because closure quantities are invariant to per-station gains and constrain the reconstruction only through inter-baseline relationships, they constrain the image less directly than pixel-space metrics do. Table~\ref{tab:bh} highlights this distinction, and Figure~\ref{fig:qual-bh} shows reconstructions at two coverage levels. At every coverage level, the method with the highest aligned PSNR does not achieve the best fit to the closure data; its normalized residuals remain well above the expected noise level despite its higher image-quality scores. In scientific inverse problems, image quality alone is insufficient, and reconstructions should be evaluated jointly with measurement fidelity. In terms of the $\chi^2$ fit, our method is closest to the expected noise-level value of $1$ at $3\%$ and $10\%$ coverage, where observations are most limited.

\subsection{Poisson deconvolution}
\label{sup:poisson}

\paragraph{Protocol.}
The benchmark uses FFHQ faces and 100 fluorescence-microscopy images for each point-spread function and photon level. The microscopy diffusion prior is trained on single-channel \(512\times512\) fluorescence micrograph patches from RxRx1, which contains large-scale cell-line images~\citep{sypetkowski2023rxrx1}, and the Fluorescence Microscopy Denoising (FMD) dataset, which includes confocal, two-photon, and widefield images of cells and tissues~\citep{zhang2019poisson}. 

The forward operator is a convolution, \(\mathcal{A}(x)=k\ast x\), with a synthetic Gaussian point-spread function (PSF)~\citep{zhang2007psf} for faces and microscopy and with simulated confocal and two-photon PSFs for microscopy. To set the photon level, the blurred intensity \(\mathcal A(x)\in[0,1]\) is scaled so that full intensity gives \(N\) expected photons, and the measurement is sampled as \(y\sim\mathrm{Poisson}\big(N\mathcal A(x)\big)\), with counts saturating at \(N\). We set \(N=255\lambda\) with \(\lambda\in\{0.04,0.392\}\), so \(N\approx10\) and \(100\); in the rate convention \(\mathrm{Poisson}(255\lambda x)\) of~\citet{chung2023dps}, \(\lambda=1\) corresponds to \(N=255\). At these photon counts, the noise is signal-dependent and non-Gaussian, so the data step uses the Poisson likelihood; because \(\mathcal A\) is a nonnegative convolution, its multiplicative EM update (Appendix~\ref{sup:algo-solvers}) needs only \(\mathcal A\) and \(\mathcal A^\ast\) and keeps the iterate nonnegative. We report PSNR and SSIM on images scaled to \([0,1]\), and LPIPS for faces. Remaining settings are in Appendix~\ref{sup:settings}.

\begin{table}[htbp]
\centering
\small
\caption{Poisson deconvolution on FFHQ.}
\label{tab:poisson-ffhq}
\begin{tabular}{lccc@{\hskip 1.2em}ccc@{\hskip 1.2em}c}
\toprule
& \multicolumn{3}{c}{$10$ photons} & \multicolumn{3}{c}{$100$ photons} & \\
method & PSNR & SSIM & LPIPS & PSNR & SSIM & LPIPS & s/img \\
\midrule
\multicolumn{8}{l}{\emph{likelihood-matched references and classical control}} \\
RED-diff & \B{24.80} & \B{0.721} & 0.347 & \B{27.98} & \B{0.800} & 0.213 & 35.4 \\
DPS & 24.40 & 0.690 & \B{0.245} & 25.30 & 0.681 & 0.242 & 69.0 \\
PnP-DM (Poisson) & 21.64 & 0.659 & 0.386 & 24.70 & 0.728 & 0.299 & 92.4 \\
classical (Adam-$\ell_2$) & 17.78 & 0.406 & 0.636 & 23.75 & 0.656 & 0.437 & \B{0.9} \\
\midrule
\multicolumn{8}{l}{\emph{fixed Gaussian-likelihood controls}} \\
DAPS \emph{(fixed Gaussian data step)} & 13.45 & 0.336 & 0.672 & 19.50 & 0.591 & 0.405 & 89.8 \\
PnP-DM \emph{(Gaussian)} & 9.81 & 0.376 & 0.787 & 9.83 & 0.377 & 0.786 & 98.6 \\
\midrule
\multicolumn{8}{l}{\emph{DiffOps (ours)}} \\
\B{ours} (EM) & 24.25 & 0.693 & 0.272 & 26.40 & 0.736 & \B{0.202} & 2.8 \\
\bottomrule
\end{tabular}
\end{table}

\begin{figure}[!htbp]
    \centering
    \includegraphics[width=\linewidth]{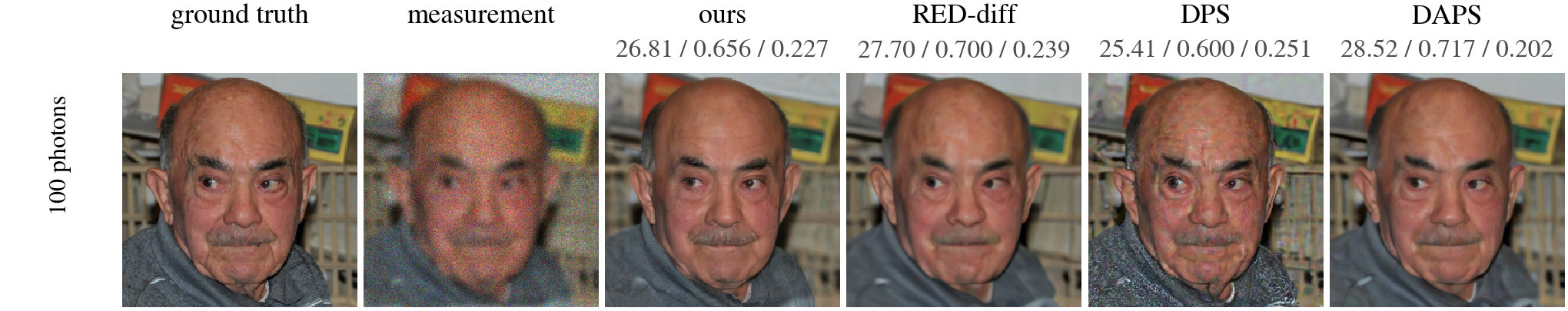}
    \par\vspace{4pt}
    \includegraphics[width=\linewidth]{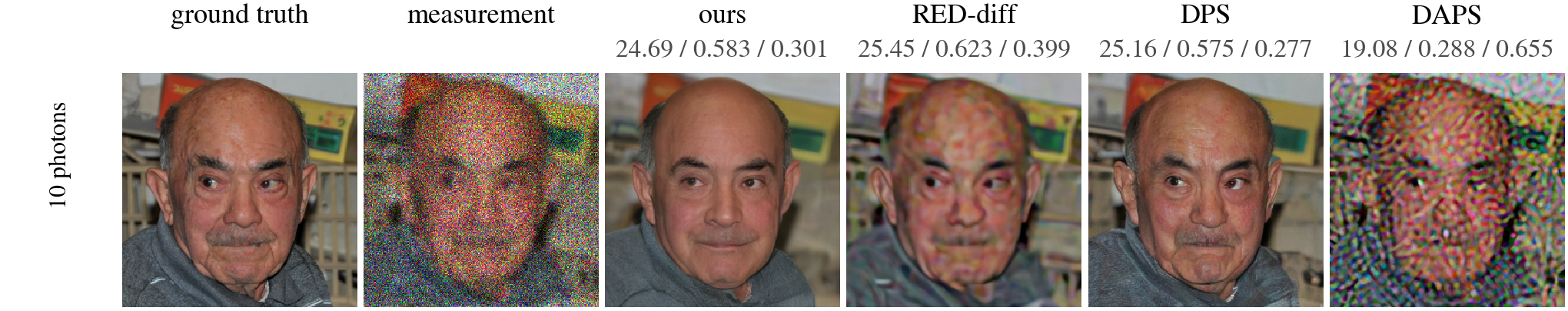}
    \caption{FFHQ Poisson deconvolution at two photon levels.}
    \label{fig:qual-poisson-ffhq}
\end{figure}

\paragraph{Likelihood-matched correction.} Table~\ref{tab:poisson-ffhq} compares methods tailored to Poisson statistics against those adapted directly from Gaussian formulations. Overall, the Poisson-matched methods perform better, consistent with Gaussian data terms ignoring the signal-dependent noise in dark regions. RED-diff attains higher PSNR and SSIM than ours, but it runs more than ten times slower, and in the examples of Figure~\ref{fig:qual-poisson-ffhq} it loses fine detail and is less robust to noise than DiffOps.

\begin{figure}[!htbp]
    \centering
    \includegraphics[width=\linewidth]{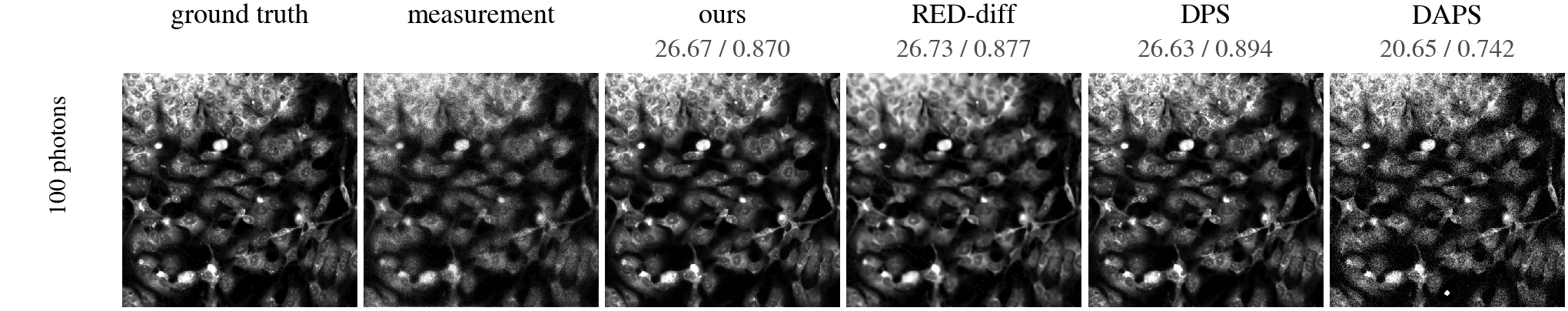}
    \par\vspace{4pt}
    \includegraphics[width=\linewidth]{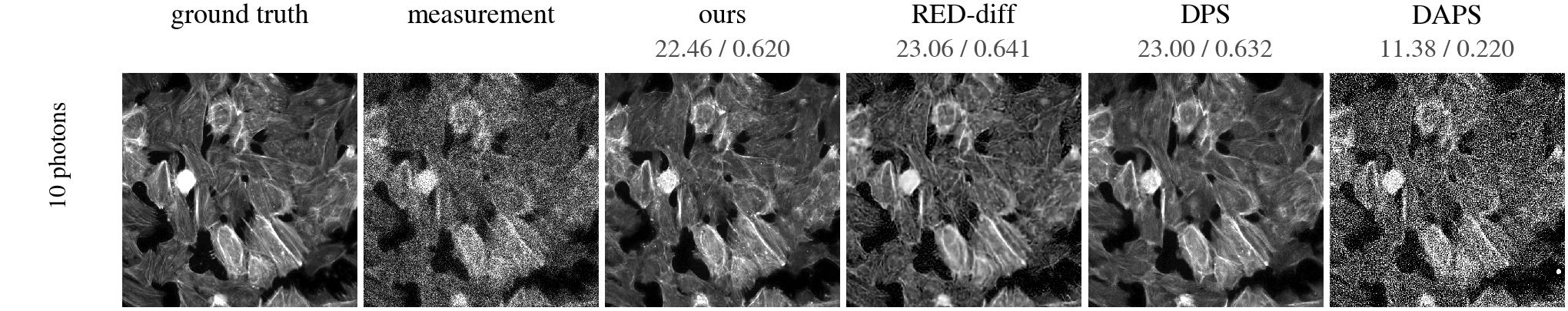}
    \caption{Microscopy reconstruction at two photon levels.}
    \label{fig:qual-micro-100}
\end{figure}

We also evaluate performance under the simulated confocal and two-photon PSFs, as shown in Table~\ref{tab:poisson-micro}. Across these comparisons, operator-aware optimization achieves competitive results with the fastest runtime among the diffusion-based methods. In the examples of Figure~\ref{fig:qual-micro-100}, our method gives reconstructions close to the ground truth and avoids overfitting to noise in biological samples.

\begin{table}[htbp]
\centering
\small
\setlength{\tabcolsep}{4.5pt}
\caption{Poisson microscopy across point-spread functions and photon levels. Each paired entry reports PSNR/SSIM.}
\label{tab:poisson-micro}
\begin{tabular}{lccccccc}
\toprule
& \multicolumn{2}{c}{synthetic Gaussian} & \multicolumn{2}{c}{confocal PSF} & \multicolumn{2}{c}{two-photon PSF} & \\
method & \shortstack{@100\\PSNR\\SSIM} & \shortstack{@10\\PSNR\\SSIM} & \shortstack{@100\\PSNR\\SSIM} & \shortstack{@10\\PSNR\\SSIM} & \shortstack{@100\\PSNR\\SSIM} & \shortstack{@10\\PSNR\\SSIM} & s/img \\
\midrule
RED-diff & \B{25.64}/.779 & \B{24.11}/\B{.700} & \B{27.26}/\B{.857} & \B{23.50}/.661 & \B{26.48}/.819 & \B{24.28}/.708 & 78 \\
DPS & 23.71/.737 & 21.08/.612 & 25.92/.830 & 22.44/.673 & 24.55/.779 & 21.71/.648 & 132 \\
classical (Adam-$\ell_2$) & 24.39/\B{.799} & 20.89/.620 & 23.22/.794 & 16.27/.443 & 24.69/\B{.823} & 19.95/.592 & \B{1.4} \\
PnP-DM (Poisson) & 23.40/.602 & 14.21/.201 & 23.80/.632 & 14.43/.203 & 23.82/.643 & 14.52/.210 & 195 \\
DAPS & 20.13/.551 & 17.64/.356 & 22.44/.726 & 13.10/.295 & 20.84/.606 & 16.14/.333 & 221 \\
\midrule
\B{ours} (EM) & 24.09/.771 & 21.63/.685 & 26.24/.843 & 22.25/\B{.703} & 24.91/.809 & 22.08/\B{.711} & 5.8 \\
\bottomrule
\end{tabular}
\end{table}

\subsection{Inverse scattering on ill-conditioned dense systems}
\label{sup:scatter}

\paragraph{Protocol.}
The benchmark follows the InverseBench linear inverse-scattering setting, with $100$ test permittivity fields of HL60 cell nuclei~\citep{wiesner2019cytopacq} on a $128\times128$ grid, illuminated by $20$ transmitters and measured by $360$ receivers on a surrounding circle. Under the first Born approximation, $\mathcal A(x)=\big(G\,\mathrm{diag}(u^{\rm in}_\ell)\,x\big)_{\ell=1}^{20}$ propagates the scattering potential $x$, weighted by each incident field $u^{\rm in}_\ell$, to the receivers through the free-space Green's function $G$. The result is a linear but dense and severely ill-conditioned $7200\times16384$ complex system with no convolutional structure for an FFT solve, so the data step applies matrix-free conjugate gradients to the regularized normal equations, in which $\lambda_t$ damps the poorly conditioned directions. Measurements carry complex Gaussian noise with $\sigma_y=10^{-4}$. Fields are mapped to $[0,1]$ with the benchmark's $0.5$ un-normalization factor, on which we report PSNR, SSIM, and relative $L_2$ error. Remaining settings are in Appendix~\ref{sup:settings}.

\begin{table}[!htbp]
\centering
\caption{Inverse-scattering quantitative comparison.}
\label{tab:scatter}
\begin{tabular}{lcccc}
\toprule
method & PSNR $\uparrow$ & SSIM $\uparrow$ & relative $L_2$ $\downarrow$ & s/img $\downarrow$ \\
\midrule
RED-diff & 36.57 & 0.981 & 0.045 & 24.0 \\
DDNM & 36.15 & 0.936 & 0.047 & 34.7 \\
DAPS & 34.88 & 0.955 & 0.054 & 147.2 \\
PnP-DM & 34.62 & 0.969 & 0.056 & 206.4 \\
FISTA-TV (classical) & 33.80 & 0.961 & 0.062 & \B{5.4} \\
DPS & 32.01 & 0.850 & 0.076 & 39.3 \\
\midrule
ours (Krylov$\times$20, $100$ NFE) & 35.81 & 0.989 & 0.049 & 10.2 \\
ours (Krylov$\times$20, $400$ NFE) & \B{37.60} & \B{0.993} & \B{0.040} & 41.0 \\

\bottomrule
\end{tabular}
\end{table}
\begin{figure}[htbp]
\centering
\includegraphics[width=\textwidth]{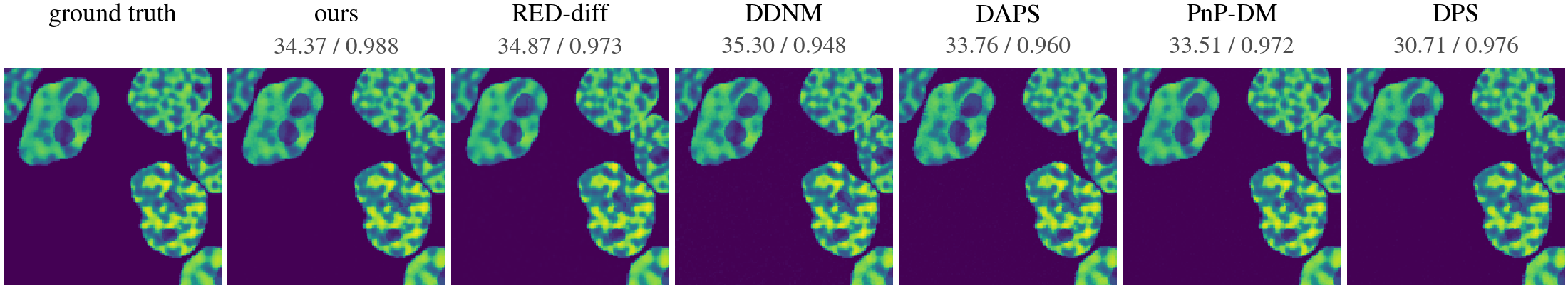}
\caption{Inverse-scattering reconstruction comparison.}
\label{fig:qual-scatter}
\end{figure}
\paragraph{Matrix-free Krylov correction on a dense system.} As shown in Table~\ref{tab:scatter}, with $400$ NFE, the matrix-free Krylov correction gives the best PSNR, SSIM, and relative $L_2$ error among all methods, and with the standard $100$ NFE it remains competitive while running faster than all diffusion baselines. Figure~\ref{fig:qual-scatter} compares the reconstructed fields. Increasing the NFE improves performance on this task, because the diffusion reference is renewed more often, whereas more inner iterations would only refine the same fixed objective.

\subsection{Single-solver control on the scientific tasks}
\label{sup:gd-control}
To isolate the effect of solver selection, we replace each task's operator-matched solver with gradient descent (GD), keeping the prior, schedule, $\beta$ and hardware fixed. Table~\ref{tab:gd-control} reports the results; the corresponding FFHQ controls are in Tables~\ref{tab:nef-results}, \ref{tab:tie}, and~\ref{tab:ffhq-matters}.

\begin{table}[htbp]
\centering
\small
\caption{Operator-matched solver versus gradient descent on the scientific tasks. Black-hole results report shift-aligned PSNR and closure $\chi^2_{\mathrm{cp}}$ at 10\% coverage. MRI and inverse scattering use $\sigma_{\min}=0.01$ (101 NFE).}
\label{tab:gd-control}
\begin{tabular}{llccc}
\toprule
task & solver & PSNR $\uparrow$ & $\chi^2_{\mathrm{cp}}$ & s/img \\
\midrule
black hole, 10\% & L-BFGS$\times$10 & \B{23.90} & \B{1.25} & 2.9 \\
                 & GD$\times$10     & 23.07 & 2.60 & 4.0 \\
                 & GD$\times$30     & 23.57 & 1.74 & 9.6 \\
\addlinespace
MRI, simulated   & CG$\times$20     & \B{32.86} & -- & 5.6 \\
                 & GD$\times$20     & 32.52 & -- & 5.7 \\
MRI, raw         & CG$\times$2      & 28.09 & -- & 4.4 \\
                 & GD$\times$2      & 28.11 & -- & 4.4 \\
\addlinespace
inverse scattering & CG$\times$5    & \B{34.78} & -- & 4.3 \\
                   & GD$\times$10   & 34.63 & -- & 6.0 \\
\bottomrule
\end{tabular}
\end{table}

\clearpage
\section{Experimental Settings}
\label{sup:settings}

This section collects the settings shared by the experiments in this
paper. Datasets, forward operators, measurement models,
and evaluation metrics are stated in the protocol of each experiment. Baselines use their released
implementations with their recommended task settings.

Table~\ref{tab:settings} summarizes the configurations for all reported DiffOps results. Every experiment employs Algorithm~\ref{alg:outer} with a polynomial ($\rho=7$) noise schedule from $\sigma_t=100$ to $\sigma_{\min}$ ($\bar\sigma=1$). Hyperparameters follow deterministic rules:
\begin{itemize}
  \item \textbf{Solvers and step sizes} follow Table~\ref{tab:solvers} based on operator structure (Section~\ref{sec-pipeline}). Iterative solvers terminate at the maximum iteration budget or when updates fall below tolerance ($10^{-6}$ for CG).
  \item \textbf{Likelihood weight $\beta$} is set by noise model: $\beta=2$ for FFHQ Gaussian noise; $\beta=1$ for Poisson, black hole, and inverse scattering data; $\beta=0$ for noiseless tasks; and $\beta=10^{-3}$ for raw MRI (the InverseBench equivalent of $\beta=1$).
  \item \textbf{Inner iterations} are fixed per solver class: $20$ for gradient-based iterative solvers, $10$ for L-BFGS, $5$ for EKI, $2$ for Gauss--Newton, and $1$ for EM. Raw MRI uses $2$ CG iterations, matching the ablation choice in Table~\ref{tab:mri-abl}.
\end{itemize}

\begin{table}[htbp]
\centering
\small
\setlength{\tabcolsep}{5pt}
\caption{Reported DiffOps configurations. Shared settings are stated in the
text; only task-specific choices are shown.}
\label{tab:settings}
\begin{tabular}{@{}llcccc@{}}
\toprule
problem & solver & inner & $\beta$ & NFE & $\sigma_{\min}$ \\
\midrule
FFHQ $4\times$ downsampling & GD & 20 & 2 & 50 & 0.1 \\
FFHQ Gaussian blur & Wiener & --- & 2 & 50 & 0.1 \\
FFHQ motion blur & FISTA & 20 & 2 & 50 & 0.1 \\
FFHQ box inpainting & EKI & 5 & 2 & 50 & 0.1 \\
FFHQ high dynamic range & EKI & 5 & 2 & 50 & 0.1 \\
FFHQ nonlinear blur & Gauss--Newton & 2 & 2 & 50 & 0.1 \\
FFHQ phase retrieval & DR $\to$ GD  & 20 & 2 & varied & 0.1 \\
\addlinespace
multi-coil MRI, simulated & CG & 20 & 0 & 100 & 0.01 \\
multi-coil MRI, raw & CG & 2 & $10^{-3}$ & 100 & 0.01 \\
black-hole imaging & L-BFGS & 10 & 1 & 100 & 0.1 \\
inverse scattering & CG & 20 & 1 & 100 & 0.01 \\
Poisson deconvolution (FFHQ) & EM & 1 & 1 & 100 & 0.1 \\
Poisson microscopy & EM & 1 & 1 & 100 & 0.1 \\
\bottomrule
\end{tabular}
\end{table}

\end{document}